\pdfoutput=1
\documentclass[aps,prd,onecolumn,superscriptaddress,preprintnumbers,nofootinbib, a4paper]{revtex4}

\usepackage[utf8x]{inputenc}
\usepackage{amssymb,amsmath,mathrsfs,enumerate}
\usepackage{graphicx,rotate, multirow}
\usepackage{braket}
\usepackage[normalem]{ulem}
\usepackage{wrapfig}
\usepackage[textfont=it,labelfont=bf]{caption}
\usepackage{bm}
\usepackage{lineno}
\usepackage{color}
\usepackage{bbold}
\usepackage{xcolor}
\usepackage{fancyhdr}
\usepackage{geometry}
\usepackage{float}
\long\def\rpl#1!!#2!!{\textcolor{red}{#1} \textcolor{blue}{#2}}

\usepackage{subcaption}
\usepackage{tikz}
\usepackage{graphicx}
\usepackage{enumitem}
\usetikzlibrary{fit}
\usetikzlibrary{arrows.meta,calc}
\usepackage[colorlinks=true,
linkcolor=red,
urlcolor=blue,
citecolor=blue,
hyperfootnotes=false]{hyperref}
\usepackage{orcidlink}
\makeatother

\newcommand{\bea}{\begin{eqnarray}}
\newcommand{\eea}{\end{eqnarray}}

\newcommand{\be}{\begin{equation}}
\newcommand{\ee}{\end{equation}}
\def\beq{\begin{equation}}
\def\eeq{\end{equation}}
\newcommand{\ba}{\begin{eqnarray}}
\newcommand{\ea}{\end{eqnarray}}
\def\ifmath#1{\relax\ifmmode #1\else $#1$\fi}
\def\eq#1{Eq.~(\ref{#1})}
\def\eqs#1#2{Eqs.~(\ref{#1}) and (\ref{#2})}

\def\eqthree#1#2#3{Eqs.~(\ref{#1}), (\ref{#2}) and (\ref{#3})}

\usepackage{physics}

\allowdisplaybreaks

\newcommand{\AddrCFTP}{%
Departamento de Física and CFTP, Instituto Superior Técnico\\
Universidade de Lisboa, 
Av.\ Rovisco Pais 1, 1049-001 Lisboa, Portugal }

\begin{document}

\title{Machine Learning uncovers new regions of Aligned 2HDM parameter space} 
\author{João A. C. Matos \orcidlink{0009-0001-0267-8689}}\email{joao.a.costa.matos@tecnico.ulisboa.pt}
\affiliation{\AddrCFTP}
 \author{João  P.~Silva \orcidlink{0000-0002-6455-9618}} \email{jpsilva@cftp.ist.utl.pt}
 \affiliation{\AddrCFTP}
\renewcommand*{\thefootnote}{\arabic{footnote}}
\setcounter{footnote}{0}

\begin{abstract}

The Aligned two Higgs doublet model (2HDM) poses a wider range of phenomenological possibilities than the popular Natural Flavour Conservation scenario. However, in contrast with the latter, its more general flavour structure is not stable under the renormalization group evolution. 
Hence, an analysis of radiatively induced flavour-changing neutral couplings is necessary to test the viability of this ansatz.
This study has been carried out in the literature mainly through the lens of a first-order approximation, with few studies performing a full numerical resolution.
The scarcity of numerical studies can be tied to the inherent difficulty of the problem.
This same difficulty lead previous numerical solutions to use
simplified assumptions, narrowing the tested parameter space.

In this work, we impose the alignment condition at the Planck scale,
without any further initial constraints at that scale. 
We perform a full numerical resolution of the renormalization
evolution of the Yukawa matrices in the Aligned 2HDM.
With the aid of Machine Learning techniques, we efficiently scan all
available parameter space which successfully reproduces the
flavour observables at $m_Z$ and does not develop a Landau Pole during the evolution. 
We are able to recover previous results from the literature and extend them
by finding new viable parameter space. We argue that these new regions were
previously unexplored due to limitations of the methodology employed.
This motivates rekindled attention to these newly found regions,
as they may offer new phenomenological possibilities.

\end{abstract}

\maketitle

\section{\label{sec:intro}Introduction}

When working with N-Higgs Doublet Models (NHDM), one direct consequence of the extended scalar sector is the enrichment of the Yukawa sector with multiple Yukawa matrices per fermion type.
In its most general state, this enhancement entails the appearance of Flavour-Changing Neutral Couplings (FCNC) at tree level, which are strongly restrained by extensive experimental data, as showcased in Refs.~\cite{Crivellin:2013wna,Gait_n_2016,Altunkaynak_2015,Kim_2015,Benbrik_2016,Gori:2017tvg,Egana-Ugrinovic:2019dqu,Sher:2022aaa,Cho:2017jym,Bernal:2023aai,Chiang:2017etj}. Therefore, ways to naturally avoid or suppress FCNC are of utmost 
interest in the study of NHDM.

One possibility, introduced independently by Glashow, Weinberg and by Paschos~\cite{PhysRevD.15.1958,Paschos:1976ay}, proposes that to naturally avoid FCNC coming from the scalar sector, the mass matrix of each fermion type should only have a contribution from a single doublet, constituting what is called Natural Flavour Conservation (NFC). It was later realised that this scenario can be implemented through the imposition of $U(1)$-like symmetries\footnote{Here, a $U(1)$-like symmetry refers to a symmetry whose action on complex fields can be expressed as a phase rotation, $\phi_a \rightarrow e^{i q_a\theta}\phi_a$, where $q_a$ denotes the charge of the field $\phi_a$. For a continuous $U(1)$ symmetry, $\theta$ is a continuous parameter, whereas for a discrete $\mathbb{Z}_N$ symmetry, it is restricted to discrete values, $\theta = 2\pi k/N$, with $k=0,\ldots,N-1$. This terminology therefore encompasses both the continuous group $U(1)$ and the discrete cyclic groups $\mathbb{Z}_N$.} on the Lagrangian, leading to five different types of NHDM~\cite{Yagyu_2016}. 

Nevertheless, the enforcement of NFC can be very restrictive, as it drastically narrows the phenomenological possibilities by limiting the Yukawa sector of the theory to only one Yukawa matrix per fermion type. Thus, it is compelling to explore more general scenarios that still prevent FCNC and have richer parameter spaces that can entail new phenomenology. 
In this context, Ref.~\cite{Pich_2009} introduced the Aligned 2 Higgs Doublet Model (2HDM) as a broader solution. In this ansatz, the Yukawa matrices of each fermion type are proportional to one another, and thus simultaneously diagonalizable, avoiding FCNC at tree level. This solution is easily generalised to NHDM~\cite{Penuelas:2017ikk}.
Since then, the phenomenology of the Aligned 2HDM has been extensively studied in the literature, both in flavour and non-flavour observables~\cite{Jung_2010,Pich_2010,Braeuninger:2010td,Bijnens_2012,Enomoto:2015wbn,DelleRose:2019ukt,Wang:2020kov,Wang:2013sha,Gori:2017qwg,Ferreira:2015rha,Penuelas:2017ikk,Eberhardt:2020dat,Wang:2021zfp,Karan:2023kyj,Coutinho:2024zyp,Lee:2021oaj,Kanemura:2021dez,Enomoto:2021dkl,Enomoto:2022rrl,Cai:2022xha,Kanemura:2022cth,Connell:2023jqq,Cai:2024xjq,Hu:2016gpe,Davila:2025goc,Conaci:2026djb,Li_2014,abbas2015flavourchangingdecaysalignedtwohiggsdoublet,Jung_2011,Jung_2012,Celis_2013,Celis_2013_dez,Ilisie_2014,Jung_2014,Ilisie_2015,Cherchiglia:2016eui,Chang:2015rva,Hu:2017qxj,Altmannshofer:2012ar,Bai:2012ex,Duarte:2013zfa,Ayala:2016djv,Han:2015yys,Mileo:2014pda,Cree:2011uy,Serodio:2011hg,Lopez-Val:2013yba,Akeroyd:2012yg,pranjali2026nonresonantflavouredleptogenesisaligned}.

Still, when expanding beyond the symmetry-protected scenarios of NFC, one needs to ensure that the model remains ``natural''. This means that the radiative corrections should not severely alter the assumed hypothesis. As an example, consider the Cheng-Sher ansatz~\cite{PhysRevD.35.3484}, used to study FCNC in the 2HDM. In it, the off-diagonal entries of the Yukawa matrices
were parametrized with the geometric mean of the masses of the two fermions involved, rendering the FCNC suppressed.
When taking into account the Renormalization Group Equations (RGE) evolution of the Yukawa matrices within this ansatz, it was shown in Refs.~\cite{CVETI__1999,Cveti__1998} that the FCNC remain suppressed at other energy scales. Thus, this ansatz was deemed natural.

Regarding the Aligned 2HDM, it was first shown in Ref.~\cite{Ferreira_2010} that the alignment condition is not stable under the RGE evolution of the Yukawa matrices. Hence, radiative corrections regenerate the off-diagonal entries at different energy scales, spoiling the alignment condition.
In the literature, these contributions were studied in two different approaches: through a first-order approximation of the RGE, called the Leading Log Approximation (LLA)~\cite{Braeuninger:2010td,Penuelas:2017ikk,Li_2014,abbas2015flavourchangingdecaysalignedtwohiggsdoublet}, and through a full numerical solution of the RGE~\cite{Gori:2017qwg}. 
These studies showed that the FCNC introduced by the radiative corrections are suppressed and within the experimental bounds. 
Moreover, this suppression can be tied to the fact that the Aligned 2HDM constitutes an implementation of the Minimal Flavour Violation (MFV) hypothesis, as pointed out in Refs.~\cite{Pich_2009,Jung_2010,Braeuninger:2010td,Gori:2017qwg,Penuelas:2017ikk}. 
Comparing both approaches, it should be highlighted that Ref.~\cite{Braeuninger:2010td} reported good agreement between the LLA and the full numerical solution within a factor of $2.5$. However, Ref.~\cite{Gori:2017qwg} verified that this conclusion was only valid for small alignment parameter values and that otherwise both approaches greatly differed. 

Furthermore, it was later realised by Refs.~\cite{Botella:2015yfa,BotellaOlcina:2020kvb,Botella:2020xzf} that one-loop RGE-stable solutions can be found within the Aligned ansatz if one allows the alignment parameters to run with the energy scale. However, these specific cases are not symmetry-protected and thus can become unstable with higher-order corrections. Thus they were dubbed Quasi-Stable solutions. For phenomenological studies within Quasi-Stable 2HDMs we refer to Refs.~\cite{Botella:2015yfa,BotellaOlcina:2020kvb,Botella:2020xzf,Botella:2022rte}.

The reason for the reduced number of numerical studies when compared
to the analytical approximation analysis is tied to the difficulty of
the associated problem.
As portrayed in Ref.~\cite{Gori:2017qwg}, the numerical resolution
of the Yukawa RGE in the Aligned 2HDM is a problem of coupled differential
equations with boundary conditions at different energy scales.
\textit{A priori}, one has no idea which suitable aligned Yukawa matrices
at a high energy scale successfully reproduce the experimental flavour
structure measured at a low energy scale. (For simplicity, we sometimes refer to this as
``reproducing the Standard Model'', SM.) Hence, a viable solution is to
start at the low energy scale with the known Yukawa matrices
(besides some free parameters stemming from the 2HDM) and then solve the
problem interactively by running between the two energy scales and imposing
the boundary conditions, until a viable point is found.
This was the approach of Ref.~\cite{Gori:2017qwg}.
However, this type of solution can be computationally
demanding and thus time-consuming. Moreover, one can worry that
by starting with ``approximate valid points'', one gets access to a
reduced region of the total parameter space.
These are the types of problems in which Machine Learning (ML) techniques can thrive. As was shown in Refs.~\cite{deSouza:2025bpl,Boto:2025ovp}, which applied them to the exploration of the parameter space of the complex 3HDM, these techniques can efficiently explore parameter spaces where traditional techniques fail to do so. Furthermore, with the ML algorithm one can find new phenomenological scenarios of the model which were unobtainable by traditional techniques that used already known valid points from limiting cases of the model. 

In this work, we study the renormalization evolution of the Aligned 2HDM ansatz with the aligned condition imposed at a high-energy scale, $\Lambda=10^{19}$ GeV. We focus on the available parameter space at this scale that is able to reproduce the experimental flavour observables (fermion masses and CKM matrix) at a low energy scale, chosen to be $m_Z$, and that does not develop Landau Poles.
Similar studies have been performed by Refs.~\cite{Bijnens_2012,Gori:2017qwg}
using the experimental observables as input, before a first RGE run up to the Plank scale.
Ref.~\cite{Bijnens_2012} imposed the alignment condition at the low energy scale and,
using the experimental input, derived bounds on the alignment parameters.
On the other hand, Ref.~\cite{Gori:2017qwg} imposed the alignment condition at the high energy scale.
Yet, they still used the SM flavour input as described before.
In our implementation, we do not use the experimental observables as input and start at the high energy scale with completely general aligned Yukawa matrices. We then employ Machine Learning techniques to efficiently explore the parameter space and uncover viable regions.

We begin by introducing the most general Yukawa structure of an NHDM in Section~\ref{sec:Yukawa_L}. We also present the Alignment ansatz and its RGE non-stability. We then follow in Section~\ref{sec:A2HDM} by developing the realization of the Alignment ansatz in the 2HDM.
In Section~\ref{sec:Implementation} we describe our implementation of the renormalisation running of the Yukawa matrices in the Aligned 2HDM. 
Finally, we discuss our results in Section~\ref{sec:Results} and present our conclusions in Section~\ref{sec:Conclusions}.

\section{The Yukawa Lagrangian}\label{sec:Yukawa_L}

The most general Yukawa Lagrangian of an NHDM can be written as~\cite{Botella_1995}:
\begin{equation}
	-\mathcal{L}_{\text{Yukawa}} = \bar{Q}_L \Gamma_i \Phi_i n_R + \bar{Q}_L \Delta_i \tilde{\Phi}_i p_R + \bar{L}_L \Pi_i \Phi_i \ell_R + \text{h.c.} \,,
	\label{eq:NHDM_YukawaL}
\end{equation}
where $\Gamma_i$, $\Delta_i$ and $\Pi_i$ are general $3\times3$ complex matrices,
denoting the Yukawa matrices of the down-type quarks, up-type quarks and charged leptons,
respectively.
It is easy to see that, upon a unitary transformation of the doublets, namely to the Higgs Basis~\cite{Botella_1995}, the Yukawa matrices transform as:
\begin{equation}
	\Gamma_i' = \Gamma_j U_{ji}^\dagger, \quad
	\Delta_i' = \Delta_j U_{ji}^\dagger, \quad
	\Pi_i' = \Pi_j U_{ji}^\dagger \,.
\end{equation}

The fermion mass matrices, forbidden by the Standard Model gauge symmetry, are generated from these Yukawa matrices after the Electroweak Spontaneous Symmetry Breaking (SSB) and are given by:
\begin{equation}
	M_d = \frac{1}{\sqrt{2}} \Gamma_i v_i, \quad
	M_u = \frac{1}{\sqrt{2}} \Delta_i v_i, \quad
	M_{\ell} = \frac{1}{\sqrt{2}} \Pi_i v_i \, , 
	\label{eq:NHDM_Yukawa_mass_matrices}
\end{equation}
where $v_i$ is the vaccum expectation value ($vev$) of the $i$-th doublet.
These can be bi-diagonalised by rotating the fermionic fields into their mass eigenstates:
\begin{equation}
 p_L=U_L^p u_L , \quad p_R=U_R^p u_R\, ,\quad n_L=U_L^n d_L\, , \quad n_R=U_R^n d_R\, ,\quad \ell_L=U_L^e e_L\, , \quad \ell_R=U_R^e e_R\,    \, ,
\label{eq:SM_fermion_massbasis}
\end{equation}
leading to:
\begin{equation}
   {(U_L^n)}^\dagger M_d\, U_R^n \equiv   D_d\, ,
\quad {(U_L^p)}^\dagger M_u\, U_R^p\equiv  D_u,
\quad {(U_L^{e})}^\dagger M_{\ell}\, U_R^{e} \equiv D_{\ell} \, ,
\label{eq:SM_Diag_mass}
\end{equation}
resulting in the fermion masses,
$D_u=\text{diag}(m_u,m_c,m_t)$,
$D_d=\text{diag}(m_d,m_s,m_b)$,
and $D_{\ell}=\text{diag}(m_e,m_\mu,
m_\tau)$,
and the CKM~\cite{bib:CKM-Cabibbo,Kobayashi:1973fv}
matrix $V_{\text{CKM}}={(U^p_L)}^\dagger U^n_L$, which arises from the misalignment of the
left down- and up-quark fields' mass bases.

The other combinations of the Yukawa matrices, orthogonal to those of \eq{eq:NHDM_Yukawa_mass_matrices}, $N_{d/u/\ell}^i$, remain general complex matrices, responsible for fermion-scalar interactions.
Due to their generality, the transformations of \eq{eq:SM_fermion_massbasis} do not diagonalise these matrices, and, as a consequence, they can introduce flavour-changing neutral couplings at tree level.
It is thus evident that FCNC arise in NHDMs due to the presence of multiple Yukawa matrices in each fermion sector, which are not simultaneously diagonalizable.

\subsection{The Aligned Solution}\label{subsec:Aligned_Solution}

A straightforward way to eliminate FCNC, proposed by Refs.~\cite{Pich_2009,Jung_2010}, consists of enforcing alignment between the Yukawa matrices of each fermion type. This means that the Yukawa matrices are proportional to one another:
\begin{equation}
	\Gamma_i = d_i \Gamma_1, \quad \Delta_i = u_i \Delta_1, \quad \Pi_i = e_i \Pi_1,
	\label{eq:NHDM_Align_cond}
\end{equation}
where $d_i$, $u_i$, and $e_i$ are general complex numbers with $d_1=u_1=e_1=1$.
Hence the Yukawa matrices of each sector are all diagonal in the same mass basis, and no FCNC appear at tree level.

However, it was shown in Ref.~\cite{Ferreira_2010} that the alignment condition is not stable under the RGE evolution. Consequently, FCNC reappear at different energy scales as the Yukawa matrices cease to be proportional to one another.
The one-loop RGE of the Yukawa matrices in an NHDM are given by~\cite{Grimus_2005,Ferreira_2010}:
\begin{align}
	\begin{aligned}
		\mathcal{D} \Gamma_k = a_\Gamma \Gamma_k
		+ &\sum_{l=1}^N \left[
		3\, \mathrm{tr} \left( \Gamma_k \Gamma_l^\dagger
		+ \Delta_k^\dagger \Delta_l \right)
		+ \mathrm{tr} \left(\Pi_k \Pi_l^\dagger \right) \right] \Gamma_l 
		\\ 
		+ &\sum_{l=1}^N \left(
		- 2\, \Delta_l \Delta_k^\dagger \Gamma_l
		+ \Gamma_k \Gamma_l^\dagger \Gamma_l
		+ \frac{1}{2}\, \Delta_l \Delta_l^\dagger \Gamma_k
		+ \frac{1}{2}\, \Gamma_l \Gamma_l^\dagger \Gamma_k \right),
	\end{aligned}
	\label{eq:NHDM_Gamma_RGE}
\end{align}
\begin{align}
	\begin{aligned}
		\mathcal{D} \Delta_k = a_\Delta \Delta_k
		+ &\sum_{l=1}^N \left[3\, \mathrm{tr} \left( \Delta_k \Delta_l^\dagger
		+ \Gamma_k^\dagger \Gamma_l \right)
		+ \mathrm{tr} \left(\Pi_k^\dagger \Pi_l \right) \right] \Delta_l
		\\
		+ &\sum_{l=1}^N \left(
		- 2\, \Gamma_l \Gamma_k^\dagger \Delta_l
		+ \Delta_k \Delta_l^\dagger \Delta_l
		+ \frac{1}{2}\, \Gamma_l \Gamma_l^\dagger \Delta_k
		+ \frac{1}{2}\, \Delta_l \Delta_l^\dagger \Delta_k \right),
	\end{aligned}
	\label{eq:NHDM_Delta_RGE}
\end{align}
\begin{align}
	\begin{aligned}
		\mathcal{D} \Pi_k = a_\Pi \Pi_k
		+ \sum_{l=1}^N \left[
		3\, \mathrm{tr} \left( \Gamma_k \Gamma_l^\dagger
		+ \Delta_k^\dagger \Delta_l \right)
		+ \mathrm{tr} \left(\Pi_k \Pi_l^\dagger \right) \right] \Pi_l
		+ \sum_{l=1}^N \left(
		\Pi_k \Pi_l^\dagger \Pi_l
		+ \frac{1}{2}\, \Pi_l \Pi_l^\dagger \Pi_k \right),
	\end{aligned}
	\label{eq:NHDM_Pi_RGE}
\end{align}
where $\mu$ is the renormalization energy scale, $\mathcal{D} = 16 \pi^2 \mu \frac{d}{d\mu}$, $\mathrm{tr}$ denotes the trace and the factors of $3$ are from colour.
Moreover, the $a$ factors are given by:
\begin{align}
	a_\Gamma = - 8 g_s^2 - \frac{9}{4}\, g^2 - \frac{5}{12}\, {g^\prime}^2, \quad
	a_\Delta = - 8 g_s^2 - \frac{9}{4}\, g^2 - \frac{17}{12}\, {g^\prime}^2, \quad
	a_\Pi = - \frac{9}{4}\, g^2 - \frac{15}{4}\, {g^\prime}^2,
\end{align}
with $g_s$, $g$ and $g^\prime$ being the gauge coupling constants of ${SU(3)}_C$, ${SU(2)}_L$, and ${U(1)}_Y$, respectively.

It follows almost directly that the breaking of the alignment condition is a result of the third term of the r.h.s.\ of \eqs{eq:NHDM_Gamma_RGE}{eq:NHDM_Delta_RGE}. These introduce the misalignment of the left-handed up- and down-type quark mass eigenstates into the Yukawa matrices through the mixing terms involving the $\Gamma_i$ and $\Delta_i$ matrices simultaneously.
Nonetheless, it is thus clear that for the lepton sector, in the absence of right-handed neutrinos, these solutions are stable under the RGE evolution and no off-diagonal terms are generated in the $N_{\ell}^i$ matrices~\cite{Botella:2015yfa,Braeuninger:2010td,Jung_2010}.

Furthermore, it is worth pointing out that, as shown in Ref.~\cite{Ferreira_2010}, requiring the RGE stability of the Alignment solution leads exactly to the five Types of NFC.
However, Ref.~\cite{Ferreira_2010} assumed the alignment parameters, $d_i\,,u_i\, ,$ and $e_i$, to be constant. As was noticed later by Ref.~\cite{Botella:2015yfa}, if we let the alignment parameters run with the renormalization evolution, we can arrive at different solutions. These are Quasi-stable solutions, as they are not symmetry-protected and can thus become unstable under higher-order corrections. A discussion of these solutions and their one-loop stability is reserved for Appendix~\ref{app:quasi_aligned}.

\section{The Aligned 2HDM}\label{sec:A2HDM}

As we are only interested in the RGE evolution of the Yukawa matrices,
and those, written in \eqthree{eq:NHDM_Gamma_RGE}{eq:NHDM_Delta_RGE}{eq:NHDM_Pi_RGE}, are decoupled 
from the scalar potential parameters at the one-loop level, the scalar potential and its evolution are not relevant for the present study.
Notwithstanding, one should keep in mind that the running of the quartic couplings of the scalar potential depends, at the one-loop level, on the Yukawa matrices. Thus the running of the latter could drive the breakdown of the scalar potential, and hence of the model~\cite{Bijnens_2012}. Such a study of the evolution of the scalar potential of the Aligned 2HDM was performed in Ref.~\cite{Ferreira:2015rha}.

Moving forward, as we will be dealing with fermion masses, one could argue that we should need at least
the $\beta$ parameter, defined by $\tan(\beta)=v_2/v_1$. This parameter controls the rotation to the Higgs Basis, and hence determines the coefficients of the 
linear combination of the Yukawa matrices that lead to the fermion mass matrices. 
However, as we are considering a general 2HDM potential with no imposed symmetries,
the basis chosen to write it is irrelevant. This means that we can start, without loss of generality, in the Higgs Basis, setting $\beta=0$. In other words, because we're dealing with the most general potential, the $\beta$ parameter has no physical meaning.

The Yukawa Lagrangian of the general 2HDM is given in \eq{eq:NHDM_YukawaL},
and can be written explicitly as:
\begin{equation}
	-\mathcal{L}_{\text{Yukawa}} = \bar{Q}_L \left( \Gamma_1 \Phi_1 + \Gamma_2 \Phi_2 \right) n_R + 
    \bar{Q}_L \left( \Delta_1 \tilde{\Phi}_1 + \Delta_2 \tilde{\Phi}_2 \right) p_R + 
    \bar{L}_L \left( \Pi_1 \Phi_1 + \Pi_2 \Phi_2 \right) \ell_R + \text{h.c.}
\end{equation}
The Alignment condition, which will be imposed at a high energy scale, $\Lambda$, 
can be expressed, following Ref.~\cite{Braeuninger:2010td}'s notation, as:
\begin{align}
    \Delta_1 = \cos(\psi_u)\Delta\,, &\quad \Delta_2 = \sin(\psi_u) \Delta \,, \\
    \Gamma_1 = \cos(\psi_d)\Gamma \,,&\quad \Gamma_2 = \sin(\psi_d)\Gamma  \,,\\
    \Pi_1 = \cos(\psi_e)\Pi \,,&\quad \Pi_2 = \sin(\psi_e)\Pi \,,
\end{align}
with $\psi_{u/d/e}$ general complex variables and with all matrices evaluated at the high energy scale.
As mentioned in Section~\ref{subsec:Aligned_Solution}, in the absence of right-handed neutrinos,
the alignment condition for the lepton sector is preserved by the RGE.

Writing explicitly the factors of $\tan(\beta)$, the mass matrix and $N$ matrix 
for the down sector are given by:
\begin{equation}
    M_d = \frac{v}{\sqrt{2}}\left(\cos(\beta)\Gamma_1+\sin(\beta)\Gamma_2\right)
    \,,\quad 
    N_d' = \frac{v}{\sqrt{2}}\left(-\sin(\beta)\Gamma_1+\cos(\beta)\Gamma_2\,\right),
    \label{eq:MNdef}
\end{equation}
from which we can see that, when using $\beta=0$, $\Gamma_1$ will be responsible
for the quark masses, while $\Gamma_2$ for the possible flavour-changing neutral couplings.
Similar expressions are obtained for the up-quark and lepton sectors.
To retrieve the flavour-changing neutral couplings, we need to rotate the fermionic fields into
their mass basis, following \eq{eq:SM_fermion_massbasis}, which diagonalise
the mass matrices as in \eq{eq:SM_Diag_mass}, and transform the $N'$ matrices as:
\begin{equation}
    N_d = {(U_d^{L})}^\dagger N_d'U^{R}_d \,, 
    \quad 
    N_u = {(U_u^{L})}^\dagger N_u'U^{R}_u \,.
\end{equation}

\section{Implementation of the RGE Evolution}\label{sec:Implementation}

To study the evolution of the Yukawa matrices with the energy scale, 
a code to numerically solve \eqthree{eq:NHDM_Gamma_RGE}{eq:NHDM_Delta_RGE}{eq:NHDM_Pi_RGE}
was developed. This code was then embedded in an ML algorithm, 
whose purpose was to find suitable initial parameters at the $\Lambda$ scale 
that reproduced the experimental values at $m_Z$ for the masses, CKM matrix, and gauge couplings. A schematic of the computational workflow is shown in Fig.~\ref{fig:computational_workflow} of Appendix~\ref{app:workflow}.

\subsection{%
    \texorpdfstring{Parameterisation at the $\Lambda$ scale}{Parameterisation at the Lambda scale}%
}

We start by initialising the Yukawa matrices at a high energy scale, $\Lambda$, chosen to be the Planck scale, $M_{\text{Pl}} = 10^{19}$ GeV,
at which the Alignment condition is imposed. To do so, we use our liberty to start at the fermion mass
basis at the $\Lambda$ scale:
\begin{align}
    \Delta_1 = \cos(\psi_u)\Delta \, ,&\quad \Delta_2 = \sin(\psi_u) \Delta \,, \quad \Delta =\text{diag}(u_{1},u_{2},u_{3}) \,, 
    \label{eq:A2HDM_Delta_init}\\
    \Gamma_1 =  \cos(\psi_d)\Gamma \,, &\quad \Gamma_2 =\sin(\psi_d)\Gamma \,, \quad \Gamma = V_{CKM}^{\Lambda}\text{diag}(d_{1},d_{2},d_{3})\,, 
    \label{eq:A2HDM_Gamma_init}\\
    \Pi_1 = \cos(\psi_e)\Pi\,, &\quad \Pi_2 = \sin(\psi_e)\Pi \,,\quad \Pi=\text{diag}(e_{1},e_{2},e_{3})\,,
    \label{eq:A2HDM_Pi_init}
\end{align}
with $V_{CKM}^{\Lambda}$ a CKM-like matrix at the $\Lambda$ energy scale, that appears due to the 
misalignment between the up- and down-type left-handed quark bases and for which we use the PDG parameterisation~\cite{ParticleDataGroup:2026mpi}:
\begin{equation}
    V_{CKM}^{\Lambda} = 
    \begin{pmatrix}
        1 & 0 & 0 \\
        0 & c_{23} & s_{23} \\
        0 & -s_{23} & c_{23}
    \end{pmatrix}
    \begin{pmatrix}
        c_{13} & 0 & s_{13}e^{-i\delta} \\
        0 & 1 & 0 \\
        s_{13}e^{i\delta} & 0 & c_{13}
    \end{pmatrix}
    \begin{pmatrix}
        c_{12} & s_{12} & 0 \\
        -s_{12} & c_{12} & 0 \\
        0 & 0 & 1
    \end{pmatrix}\, ,
\end{equation}
with $c_{ij}=\cos(\theta_{ij})$, $s_{ij}=\sin(\theta_{ij})$, and $\delta$ a complex phase.
Furthermore, we can use the residual freedom to re-phase the fermion fields and thus set the Yukawa diagonal entries
real and positive: $d_i, u_i, e_i \geq 0$.
In addition, we can remove the complex phase of one of the $\psi_f$ using the second doublet to relocate it to the scalar potential.
Nonetheless, we will restrict our study
to the case in which $\psi_{d/u/e}$ are real. Then, since only the relative sign between the two Yukawa matrices of each fermion type
matters, as the global sign can be absorbed by the fields, we conclude that $\psi_{d/u/e} \in [-\pi/2,\pi/2]$. 

Adding to this, as the Yukawa RGEs depend on the gauge couplings, $g$, $g'$ and $g_s$, 
we also need to compute their renormalization evolution. Their RGE for a 2HDM are given by~\cite{Branco_2012}:
\begin{align}
    \mathcal{D}g_s = -7g_s^3 \,, \quad
    \mathcal{D}g = -3g^3 \,, \quad
    \mathcal{D}g' = 7g'^3 \,,
\end{align}
which can be solved analytically, giving the following solution:
\begin{equation}
    \mathcal{D}g_i = \beta_i g_i^3 \Longrightarrow g_i(\mu) = \sqrt{\frac{{(g_i^{\Lambda})}^2}{1-\frac{\beta_i}{8\pi^2}{(g_i^{\Lambda})}^2\log{\left(\frac{\mu}{\Lambda} \right)}}}
    \,,
    \label{eq:2HDMA_gauge_evo}
\end{equation}
where $g_i^{\Lambda}$ is the value of the gauge coupling at the $\Lambda$ scale. We then initialise
the three gauge couplings at $\Lambda=10^{19}$ GeV, and use \eq{eq:2HDMA_gauge_evo} to evolve their values, which are used in the Yukawa RGE.

Gathering all of the above, we will be working with a total of $9+4+3+3=19$ free parameters at the 
$\Lambda$ scale, for which we will consider the following parameter space:
\begin{align}
	\begin{aligned}
        &d_i, u_i, e_i \in [10^{-10},\sqrt{4\pi}] \,;
        \quad 
        \psi_{d},\psi_{u},\psi_{e} \in [-\pi/2,\pi/2] \,; 
        \quad
        \theta_{12},\theta_{13},\theta_{23},\delta \in [-\pi,\pi] \,;
        \\
        &g_s^{\Lambda} \in [0.48954,0.49090] \,;
        \quad
        g^{\Lambda} \in [0.50935,0.50989] \,;
        \quad
        g'^{\Lambda} \in [0.478765,0.479433] \,,
	\end{aligned}
  \label{eq:A2HDM_Parameter_space}
\end{align}
where the ranges for the gauge couplings correspond to the transformed allowed interval at $m_Z$ by \eq{eq:2HDMA_gauge_evo}
at $\Lambda=10^{19}$ GeV, which will be clarified later. Thus, in reality, one can argue that we have only 
$16$ free parameters. Adding to that, the upper limit on $d_i, u_i, e_i$ is set in order to ensure the perturbativity of the Yukawa couplings at the high energy scale.
Moreover, we also require that the Yukawa diagonal entries
are hierarchical, i.e., $d_1<d_2<d_3$, $u_1<u_2<u_3$ and $e_1<e_2<e_3$, to not double-count the same physical parameter point, as one can always rotate the fermion fields.

\subsection{%
  \texorpdfstring{Constraints at the $m_Z$ scale}
                  {Constraints at the mZ scale}%
}

When arriving at the $m_Z$ scale, one needs to make sure that the evolved Yukawa matrices reproduce
the experimental values of the SM Yukawa sector, i.e., the fermion masses and the
CKM matrix, as well as the gauge couplings.
In the following,
we assume without loss of generality that $\beta=0$,
i.e., that we arrive at $m_Z$ in the Higgs basis.

To calculate the quark masses, we follow the procedure introduced in Ref.~\cite{BRANCO1988123}, defining the $H$ matrices:
\begin{equation}
    H_d = M_d M_d^\dagger \, , \quad H_u=M_u M_u^\dagger \, ,
\end{equation}
whose eigenvalues coincide with the squared masses of the quarks. For the leptons, as their Yukawa
matrices remain diagonal, we can directly read their masses from the absolute values of the diagonal entries.
Moreover, one could further use the traces of the $H$ matrices to compute the square modulus of 4 independent entries
of the CKM matrix. However, when constraining the CKM matrix with this method, we found that the value of the Jarlskog invariant~\cite{Jarlskog:1985ht,Wu:1985ea}, $J$, turned out to lie outside of the allowed experimental range set by the PDG~\cite{ParticleDataGroup:2026mpi}. Hence, using these 4 observables is not viable.
Thus, as we have access to the orthogonal matrices that diagonalise the mass matrices, we decided to compute the full CKM matrix and constrain the 4 parameters of the PDG parameterisation, given by the following invariant formulas:
\begin{align}
    \sin(\theta_{13}) = |V_{ub}|\,, \quad 
    \sin(\theta_{23}) = \frac{|V_{cb}|}{\sqrt{1-|V_{ub}|^2}}\,, \quad 
    \sin(\theta_{12}) = \frac{|V_{us}|}{\sqrt{1-|V_{ub}|^2}}\,, \quad 
    \delta = \arg\left[ \frac{V_{ud}V_{us}V_{cb}V_{tb}}{V_{ub}\det(V_{CKM})}\right] \, ,
\end{align}
where the last equation was first derived in Ref.~\cite{yang2026directevaluationcpphase}.
We verified that when constraining these 4 parameters, the Jarlskog invariant also lies within
the allowed experimental range.

Next, we need to compare these values with their experimental 
counterparts also evaluated at the $m_Z$ scale.
Unfortunately, not all flavour observables, especially the quark masses, are measured at this scale. 
Hence, these need to be translated to the desired energy scale. 
This was already done in Ref.~\cite{Huang_2021}, from which we take the values we need for the masses and gauge couplings. 
For the CKM matrix entries, we use the values of the PDG global fit in Ref.~\cite{ParticleDataGroup:2026mpi}, under the assumption
that this matrix does not change significantly with the renormalization running, as was verified for the
SM in Refs.~\cite{Babu:1987im,Bento:2023owf}.  
Moreover, we apply all of these constraints at $2\sigma$.
It is important to highlight as well that, as was done at the $\Lambda$ energy scale, we verify that the eigenvalues of all Yukawa matrices are inside the perturbative regime, i.e., they are smaller than $\sqrt{4\pi}$ at $m_Z$.

\subsection{Three different implementations}

\begin{figure}[htb]
\centering
\includegraphics[width=0.8\textwidth]{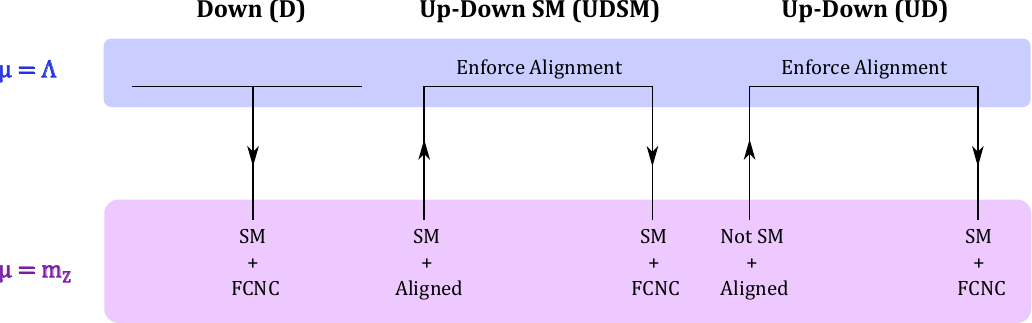}
\caption{Pictorial representation of the Down (D), Up-Down Standard Model (UDSM), and Up-Down (UD) approaches taken for the generation of valid parameter points.}\label{fig:A2HDM_Running_schemes}
\end{figure}

Intending to test different aspects of the renormalization group evolution of the Aligned 2HDM and to cross-check with the known results in the literature, we implemented our code in three different ways. These essentially differ in the way utilised to
produce valid points that are aligned at $\Lambda$ and in agreement with the SM at $m_Z$.
The different implementations are pictorially depicted in Fig.~\ref{fig:A2HDM_Running_schemes} and are described as follows:
\begin{itemize}
\item \textbf{Down (D) approach}: This approach was inspired in what was done in Ref.~\cite{Braeuninger:2010td} and essentially follows the last two subsections in order. We start at the $\Lambda$ scale with the Yukawa matrices initialised as described in \eqthree{eq:A2HDM_Delta_init}{eq:A2HDM_Gamma_init}{eq:A2HDM_Pi_init}, and then run the RGE down to $m_Z$, where we check if the constraints are satisfied. Neglecting the gauge couplings, in this approach we have a total of $16$ free parameters.

\item \textbf{Up-Down Standard Model (UDSM) approach}: This implementation mimics the numerical procedure used in Ref.~\cite{Gori:2017qwg}, in which we start at the $m_Z$ scale with the Yukawa matrices initialised as in \eqthree{eq:A2HDM_Delta_init}{eq:A2HDM_Gamma_init}{eq:A2HDM_Pi_init}, but with the diagonal entries and CKM parameters chosen such that $\Delta_1$, $\Gamma_1$ and $\Pi_1$ reproduce the SM Yukawa sector, i.e., we take the experimental masses and CKM parameters as input, leaving us with only $3$ free parameters, $\psi_{d/u/e}(m_Z)$. For the gauge couplings, we also take their central values at $m_Z$ as fixed input. Then we run the RGE up to the $\Lambda$ scale, where we need to reinforce the Alignment condition.
To do so, we continue to follow  Ref.~\cite{Gori:2017qwg}
and reinstate the second Yukawa matrix as $Y^f_2 = a_f Y^f_1$,
with $a_f$ chosen to minimise the difference:
\begin{equation}
\sum_{i,j=1}^{3}{\left|{(Y^f_2)}_{ij} - a_f {(Y^f_1)}_{ij}\right|}^2 \, \implies a_f=\frac{\mathrm{tr}\left({Y^f_1}^\dagger Y^f_2\right)}{\mathrm{tr}\left({Y^f_1}^\dagger Y^f_1\right)} \,.
\end{equation} 
Note that, when comparing with the Down approach, $a_f=\tan(\psi_f(\Lambda))$.
With the Alignment condition reinforced, we run back down to the $m_Z$ scale, where we verify if the SM observables are reproduced.

\item \textbf{Up-Down (UD) approach}: In this strategy,
we expand the previous approach by giving up~\footnote{Notice that we give up on the
initialisation at $m_Z$ before running up to the Planck scale,
but we (of course) continue to comply with the experimental
results once we run back down to $m_Z$. The full explanation of this subtle
issue will appear in Section~\ref{sec:Results} below.}
on the fixed experimental ``SM input''
in the initialisation at $m_Z$ and varying the diagonal Yukawa
entries as well as the CKM parameters within the bounds stated
in \eq{eq:A2HDM_Parameter_space}.
This brings the last two strategies closer in the sense
that we recover the $16$ free parameters.
\end{itemize}

The three implementations were cross-checked: valid points found in one were reproduced by the other two. A selection of points was also re-evaluated with independent \textit{Mathematica} code mirroring each implementation. In all cases, the results agreed within numerical precision.

Each of these procedures was embedded in an ML algorithm, whose mission was to find valid points within each approach.
To ensure the absence of Landau poles between $m_Z$ and $\Lambda$, we require that the numerical integration of the RGE converges at every point of the evolution, since a diverging coupling prevents the solver from reaching the final scale. When we want to locate a Landau Pole, we record the last energy scale at which the solver converged, which gives an estimate of the scale at which the pole occurs.

\subsection{Scanning Procedure}

As mentioned, the exploration of the parameter space portrayed by \eq{eq:A2HDM_Parameter_space} was performed with the aid of an Artificial Intelligence black-box optimisation algorithm.
This approach was first presented in Ref.~\cite{deSouza:2022uhk} and applied to efficiently explore the parameter space of the complex 3HDM in Refs.~\cite{deSouza:2025bpl,Boto:2025ovp} and to search for viable dark matter scenarios in the 2HDM2S in Ref.~\cite{Boto:2025mmn}.

This Machine Learning algorithm, the Covariant Matrix Adaptation Evolutionary Strategy (CMA-ES)~\cite{Hansen2001,hansen2023cmaevolutionstrategytutorial,nomura2024cmaessimplepractical}, searches for valid parameter points by iteratively sampling a loss function to minimise it. This function is evaluated based on the distances between the observables associated with each parameter point and their respective allowed intervals. Thus, it reflects a notion of ``how far'' each sampled point is from being viable. It needs to be mentioned that the parameters themselves can be subject to constraints too and thus added to the loss function computation. Moreover, these constraints are not limited to the theoretical and experimental restrictions presented in the previous section. We can artificially introduce our desired bounds for a given parameter or observable to explore specific regions or features of our parameter space. For example, as it was used in our analysis, we can apply this technique to test upper bounds on our parameters or observables.

Furthermore, a penalty system based on the densities of already populated regions of valid parameter space is added to the loss function. This method is known as \textit{novelty reward} and was shown in Ref.~\cite{Romao:2024gjx} to boost the algorithm's search capability. In other words, the \textit{novelty reward} pushes the algorithm away from already populated regions, helping it to explore new ones.
These penalties are applied to desired parameters or observables of the model. When a scan is performed with \textit{novelty reward} applied to a subset of parameters and/or observables, one says that this is a scan with \textit{focus} on that subset of parameters and/or observables. In the following plots, the \textit{focused} variables will be explicitly stated.

The values of $d_i$, $u_i$, and $e_i$ were generated with a logarithmic distribution, while the remaining parameters were generated with a uniform distribution. This choice to generate the diagonal entries was revealed to be more efficient in finding suitable points with lower values of $\psi_{d/u}$. Indeed, with a uniform distribution, we could hardly populate these regions, even with the use of the \textit{novelty reward} on those parameters.

\section{Results}\label{sec:Results}

As a safety check to guarantee the consistency of the developed code, we first applied the Down approach with $\psi_{d/u/e}$ chosen in such a way as to reproduce the NFC Types as well as the Quasi-Stable solutions. We verified that these set-ups are stable under the renormalization group flow, as expected. 
Moreover, using the first part of the UDSM approach and limiting the code to the SM set-up, we were able to reproduce the running of the CKM parameters as presented in Fig.~7 of Ref.~\cite{Bento:2023owf}. When adapting to the Cheng-Sher ansatz, we recreated the results of Refs.~\cite{CVETI__1999,Cveti__1998}.

The appearance of Landau Poles when running up from $m_Z$ to $\Lambda$ in the Aligned 2HDM with SM input, as done in the first step of the UDSM method, was already studied in Ref.~\cite{Bijnens_2012}, for three sets of pairwise equal alignment parameters. 
We were able to fully reproduce their results, namely their plots of Fig.~2. 
On top of that, we also performed a scan that ran from $m_Z$ to $\Lambda$ with SM input and only asked for the absence of Landau Poles. Employing ML techniques to find suitable values for the alignment parameters that avoided Landau Poles, with \textit{novelty reward} applied in $\psi_{d/u/e}(m_Z)$, we arrived 
at the following upper limits for the alignment parameters at $m_Z$:
\begin{equation}
    |a_d^\prime| \lesssim 77 \,, \quad |a_u^\prime| \lesssim 0.9 \,, \quad |a_e^\prime| \lesssim 106 \,,
    \label{eq:2HDMA_Landau_mz_limits}
\end{equation}
with $a_{d/u/e}^\prime =\tan(\psi_{d/u/e}(m_Z))$.
Note that, differently from the approach of Ref.~\cite{Bijnens_2012}
(which, as mentioned, were only performed for three sets of pairwise equal alignment parameters),
this scan was performed with all three alignment parameters varying simultaneously.

\begin{figure}[htb]
    \centering
    \includegraphics[width=0.4\textwidth]{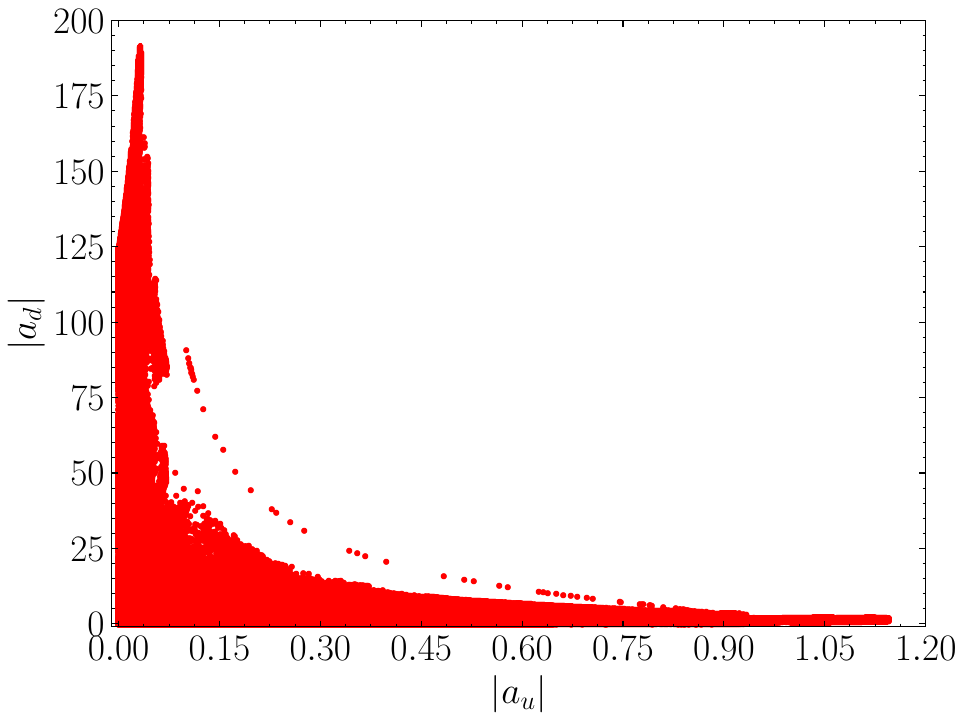}
    \caption{Allowed values for $|a_{d/u}|$ consistent with the absence of Landau Poles in the running 
    of the Yukawa RGE. Includes runs focused on $|a_{d/u}|$. This plot should be compared with Fig.~1 of Ref.~\cite{Gori:2017qwg}.}\label{fig:Howard_Plots}
\end{figure}

Moving forward, Ref.~\cite{Gori:2017qwg} studied the FCNC introduced by the RGE running of the Yukawa matrices when imposing the Alignment condition at a high energy scale. For that, they used a similar strategy to the UDSM one. Indeed, we created this implementation to reproduce their results. Concerning the absence of Landau Poles, their plot in Fig.~1 showed the allowed absolute values for the alignment parameters at $\Lambda = 10^{19}$ GeV, from which they formulated the upper limits of $|a_d| \lesssim 80$ and $|a_u|\lesssim 0.8$. 
When using our UDSM approach, we were able not only to retrieve their points, but also to find new ones outside their bounds, as shown in Fig.~\ref{fig:Howard_Plots}, pushing their boundaries to $|a_d| \lesssim 192$ and $|a_u|\lesssim 1.15$.
This plot was obtained with runs focused on $|a_{d/u}|$ with some of them requiring 
individually $|a_{d/u}| > x$, where $x$ was a chosen threshold value, to study the upper limits of these parameters. While for $|a_u|$ the algorithm was not able to find points for $x=1.5$ and hence we are more confident in its upper limit, for $|a_d|$ we only tested $x=75$ and had some difficulty in finding points closer to $190$. Thus we are less confident in this limit, as it would require a dedicated scan with $x=190$.

\begin{figure}[htb]
  \centering
  \begin{tabular}{cc}
    \includegraphics[width=0.4\textwidth]{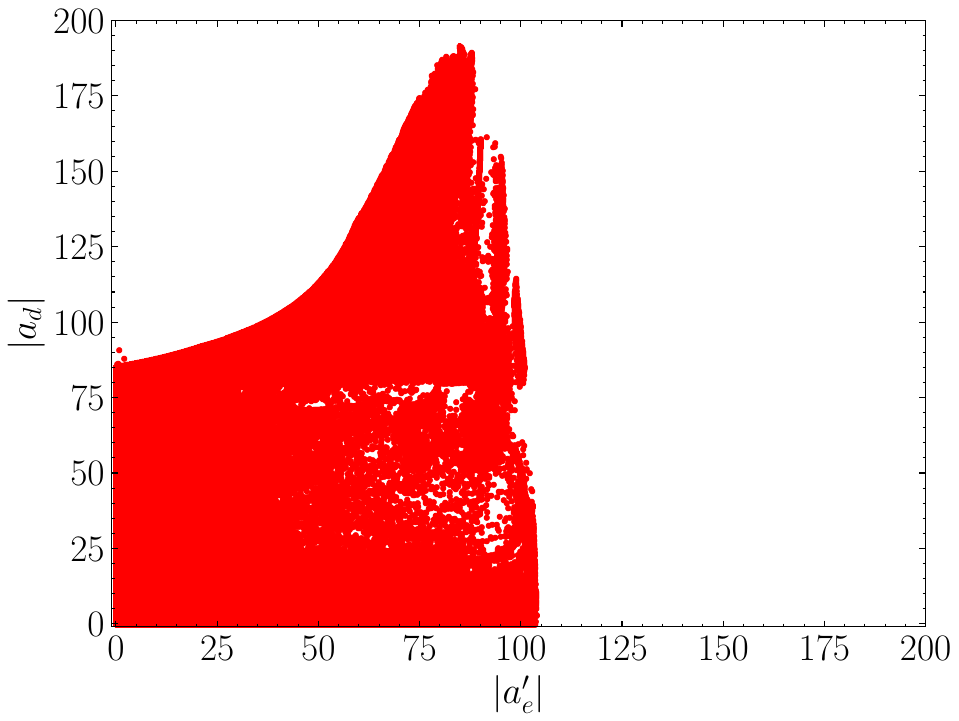}
    &
    \includegraphics[width=0.4\textwidth]{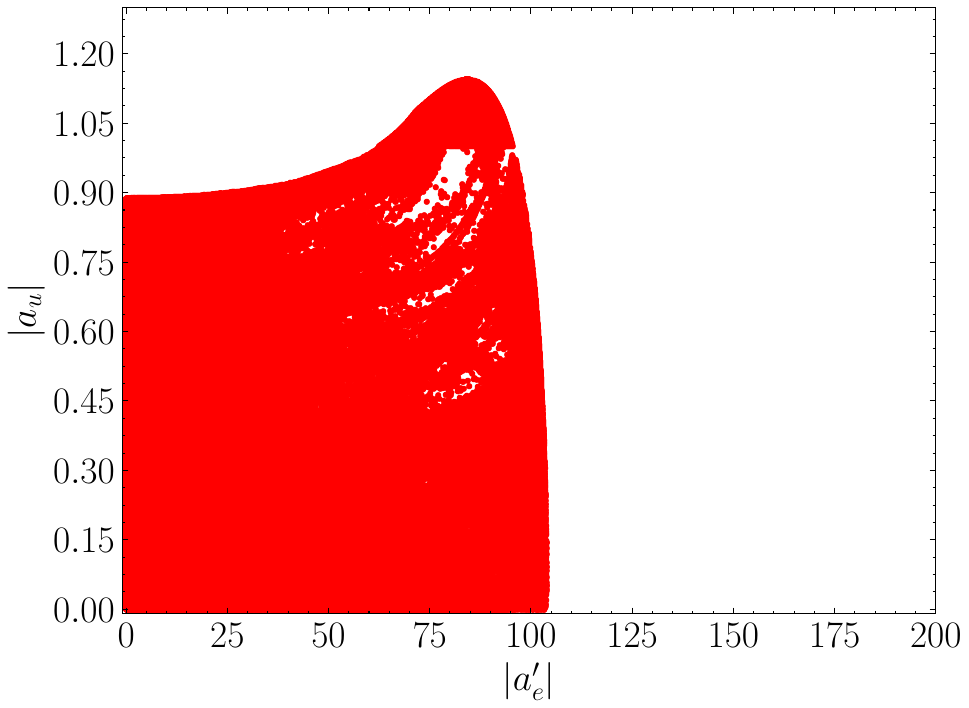}
  \end{tabular}
  \caption{Allowed values for the quark alignment parameters at high energy scale, $|a_d|$ (left) and $|a_u|$ (right), as a function of the lepton alignment parameter used in the initialisation of the UDSM procedure, $|a_e^\prime|$. Contains runs with focus on $|a_{d/u}|$.}\label{fig:Howard_ae_dependence}
\end{figure}

Moreover, it should be noted that although not mentioned specifically for their Fig.~1, Ref.~\cite{Gori:2017qwg} uses $a_e^\prime = 10$ in the initialisation of their method, while we set it free when creating the plot of Fig.~\ref{fig:Howard_Plots}. When restricting ourselves to work with $a_e^\prime = 10$ and applying the same procedure as before, we find greater difficulty generating points trespassing the boundaries of Ref.~\cite{Gori:2017qwg}, for $|a_{d/u}|$, reaching only $|a_d| \lesssim 95 $ and $|a_u| \lesssim 0.9$. The corresponding plot resembles the one from Fig.~\ref{fig:Howard_Plots} and is thus omitted. 
This signifies that the value of $a_e^\prime$ has a non-negligible impact on the allowed values of the alignment parameters at the $\Lambda$ scale, as explicitly shown in Fig.~\ref{fig:Howard_ae_dependence}. From it, we also see that the higher values of $|a_{d/u}|$ are obtained for higher values of $|a_e^\prime|$. 

The feature of high values for $|a_d|$ becomes even more expressive when one considers the UD and D approaches, as we can find feasible parameter points with $|a_d| \sim 10^3$ for the former and $|a_d| \sim 10^4$ for the latter. Meanwhile, the upper limit for $|a_u|$ remains fixed at $\sim 1.15$.
It should also be noted that within the UD approach, we find $|a_d| \sim 10^3$ even when setting $|a_e^\prime| \sim 10$ and do not find any greater difficulty in generating such points, in contrast with what happened in the UDSM approach.

\begin{figure}[htb]
  \centering
  \begin{tabular}{cc}
    \includegraphics[width=0.4\textwidth]{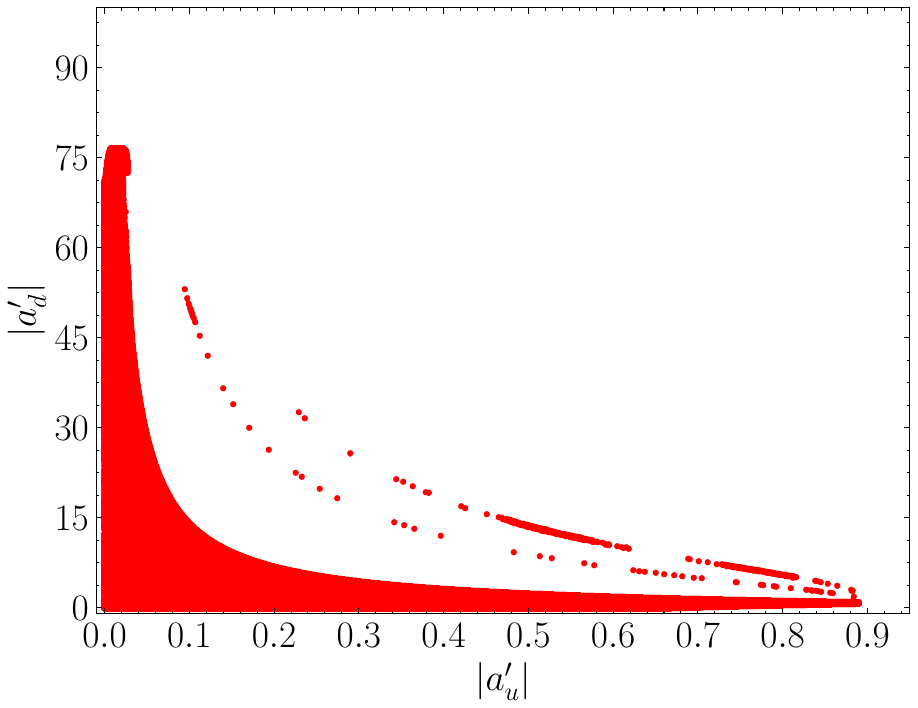}
    &
    \includegraphics[width=0.4\textwidth]{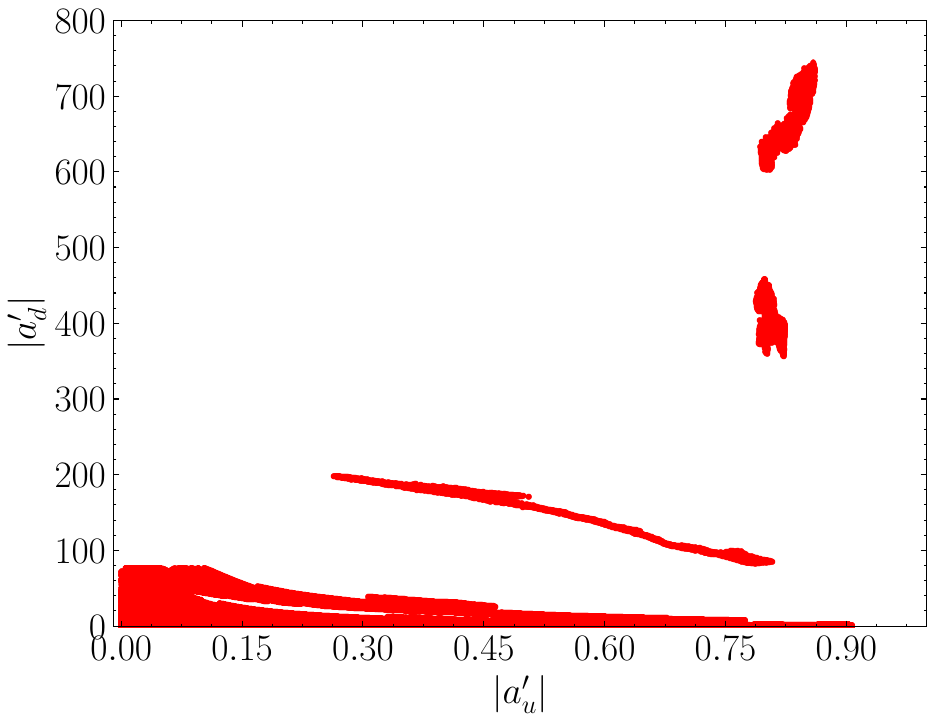}
  \end{tabular}
  \caption{Allowed values for the quark alignment parameters, $|a_d^\prime|$ and $|a_u^\prime|$, used in the initialisation of the UDSM (left) and UD (right) approaches. These plots do not contain runs focused on the displayed parameters.}\label{fig:UD_and_UDSM_aduprime}
\end{figure}

This difference between the UDSM and UD approaches can be interpreted as follows: the UDSM approach, by fixing the diagonal entries at $m_Z$ with the experimental SM input, restricts the parameter space at the $\Lambda$ scale to which it has access.
This can be seen, for example, in the plots of Fig.~\ref{fig:UD_and_UDSM_aduprime}, which show the allowed values for $|a_{d/u}^\prime|$ for both approaches. While the UDSM approach has to respect the previously derived limits of \eq{eq:2HDMA_Landau_mz_limits}, the UD approach can avoid them by choosing smaller values for the diagonal entries.
Thus, the UDSM approach ends up with stringent limits for the alignment parameters at the $\Lambda$ scale due to an incomplete view of the full parameter space. 
This narrowing of the accessible parameter space by the approach taken was already hinted at by the fact that, within the UDSM approach, fixing the value of $|a_e^\prime|$ directly influenced the allowed range of $|a_{d}|$, as shown in Fig.~\ref{fig:Howard_ae_dependence}. 

Across all three approaches, the only upper limit we can set is the one for $|a_u|$ of $|a_u| \lesssim 1.15$, as it was the only one effectively tested. We have also verified that this limit appears due to the large Yukawa top coupling at $m_Z$, $y_t(m_Z) \sim 1$, which is close to the perturbative limit of $\sqrt{4\pi}\sim 3.5$.
To test this, we performed runs letting the masses of the up, down, or both quark types at $m_Z$ be free in a set-up with only one generation of fermions. 
From these runs, we confirmed that the upper limit for the alignment parameter is dependent on the value of the corresponding fermion mass at $m_Z$, not being impacted by the other fermion types.
Moreover, while the top mass zone presented stringent upper limits for the alignment parameter, the opposite was verified for the bottom mass zone. These features are further explored in Appendix~\ref{app:2HDMAY_free_masses}.

To conclude this discussion, we highlight again that, although the running of
the scalar potential parameters was not considered,
as it does not enter the one-loop RGE of the Yukawa matrices, the antithesis is not true.
Indeed, it could be that the running of the parameters in the scalar potential
acquires Landau poles between $\Lambda$ and $m_Z$.
Hence, this running could signify the breakdown of the model,
especially for the larger values of the alignment parameters.
Nonetheless, for some selected points with high values of the alignment parameters, we have re-run them from $m_Z$ to $\Lambda=10^{19}$ GeV including the running of the $vev$, given by~\cite{Bijnens_2012,CVETI__1999,Cveti__1998}:
\begin{equation}
    \mathcal{D}(v_k) = -\sum_{l=1}^{N}\left[ 3\mathrm{tr}\left( \Gamma_l \Gamma_k^\dagger 
		+ \Delta_k \Delta_l^\dagger \right)
		+ \mathrm{tr} \left(\Pi_l \Pi_k^\dagger \right)\right] v_l + \left( \frac{3}{4}{g^\prime}^2 +\frac{9}{4}g^2\right)v_k  \,.
\end{equation}
Adding the conditions we use at $m_Z$ of $v=246$ GeV and $\tan(\beta)=0$, we found that the RGE converged up to $\Lambda$. 
However, this only confirms the validity of our choice at $m_Z$, meaning that we can choose suitable initial values at $\Lambda$ such that at $m_Z$ we get our desired vacuum structure. Thus it does not guarantee that the running of the quartic scalar parameters remains well-behaved.

\section{Conclusions}\label{sec:Conclusions}

The Aligned 2HDM, introduced in Ref.~\cite{Pich_2009}, emerged as a less restrictive solution than the common NFC hypothesis, to nullify (at a specific energy scale) flavour-changing neutral couplings at tree level in models with multiple Higgs doublets. Hence, this ansatz became a popular choice to study flavour observables in 2HDMs, as it allowed for a richer Yukawa sector. 
However,
radiative corrections spoil the alignment condition at different energy
scales~\cite{Ferreira_2010},
reintroducing radiatively FCNC into the model.
Different studies tackled these corrections through the lens of a first-order approximation of the Yukawa RGE~\cite{Braeuninger:2010td,Penuelas:2017ikk,Li_2014,abbas2015flavourchangingdecaysalignedtwohiggsdoublet}, called the leading log approximation, while fewer studies performed the full numerical resolution of these equations, finding some shortcomings of the former strategy~\cite{Gori:2017qwg}. 
This shortage of numerical studies is mainly due to the difficulty of finding suitable parameters that ensure the alignment condition at a high energy scale, while also reproducing the SM Yukawa sector at the $m_Z$ scale.

In this work, we present our approach to this issue with the employment of ML techniques to find such feasible parameter points. 
We performed our study with three different implementations of our developed code, depicted in Fig.~\ref{fig:A2HDM_Running_schemes}, that fundamentally differ in the method used to arrive at suitable parameters at the $\Lambda = 10^{19}$ GeV scale, intending to reproduce literature results and compare the different strategies.
We have verified that these three implementations are consistent with each other and have cross-checked them with independently developed \textit{Mathematica} codes, which reproduced the same results for a handful of selected points.

With our code, we were able to reproduce the results of Ref.~\cite{Bijnens_2012}, concerning the appearance of Landau Poles when running the Yukawa RGE from $m_Z$ to $\Lambda$. Starting with the Alignment condition imposed at $m_Z$ and with the SM experimental masses and CKM parameters, we extended their results for the upper limits on the absolute values of the alignment parameters to those of \eq{eq:2HDMA_Landau_mz_limits}.

When pivoting to the results of Ref.~\cite{Gori:2017qwg} concerning the appearance of Landau Poles, where alignment is imposed at $\Lambda=10^{19}$ GeV, we recovered their viable parameter points. Furthermore, we were able to extend the available parameter space, expanding their boundaries on the absolute values of the alignment parameters, $|a_{d/u}|$, as shown in Fig.~\ref{fig:Howard_Plots}.
We argue that these new feasible parameter points comprise undiscovered parameter space, which was not accessible by the methodology employed by Ref.~\cite{Gori:2017qwg},
mirrored here by our UDSM approach.
We support this justification by comparing the UD and UDSM approaches. 
The UDSM approach starts at $m_Z$, using the experimental fermion masses and CKM parameters to fix thirteen of the total sixteen parameters of the Yukawa sector. Consequently, it is subject to the limits of \eq{eq:2HDMA_Landau_mz_limits}. By contrast, the UD approach leaves these parameters free, finding a larger viable parameter space for the alignment parameters used for initialisation at $m_Z$, $a_{d/u}^\prime$, as shown in Fig.~\ref{fig:UD_and_UDSM_aduprime}.
Furthermore, we investigated the dependence of the upper value of the alignment parameters at $\Lambda$ on the leptonic alignment parameter used for initialisation at $m_Z$, $a_e^\prime$, a step common to both approaches.
We found that, within the UDSM approach, the higher values for $|a_{d/u}|$ are only accessible for $|a_e^\prime|\sim100$, while for lower values of $|a_e^\prime|\sim10$ we recover the limits of Ref.~\cite{Gori:2017qwg}.

For the alignment parameters imposed at $\Lambda=10^{19}$ GeV, $|a_{d/u}|$, we obtained a consistent upper bound across all implementations for the up sector, $|a_u|\lesssim 1.15$, which we note is highly dependent on the top Yukawa coupling at $m_Z$. In the down sector, we found viable points with $|a_d| \sim 10^4$, but our analysis did not establish a corresponding upper limit.
Notwithstanding, we remark that the running with the energy scale of the potential parameters, which we have not implemented as it does not impact the Yukawa RGE at one-loop, is influenced by the Yukawa sector. Hence, it could lead to a breakdown of the model, particularly for the parameter points with large alignment parameters.
To investigate this issue, we implemented the RGE evolution of the $vev$ for selected points with large values of $|a_d|$ and found that it converged between $m_Z$ and $\Lambda=10^{19}$ GeV. However, this only guarantees the generality of our chosen vacuum structure at $m_Z$ and not that the potential parameters are well-behaved.

We hope that this work motivates new attention to the numerical study of the renormalization group evolution of the Aligned 2HDM, as we have shed some light on newly available parameter space, which could entail new phenomenological implications.

\section*{Acknowledgments}
\noindent
We are grateful to Jo\~{a}o Belas, Rafael Boto, Howard Haber, and Miguel Nebot for early discussions on related work.
This work is supported in part by the Portuguese
Fundação para a Ciência e Tecnologia (FCT) under
Contracts UIDB/00777/2020, and UIDP/00777/2020.
The FCT projects are partially funded through
POCTI (FEDER), COMPETE, QREN, and the EU.
The authors acknowledge the limited use of OpenAI's ChatGPT and Anthropic's Claude for proofreading purposes, namely spelling and grammatical corrections and assistance with notational consistency, as well as for the identification of errors in the code developed for this work. All scientific content, including the underlying ideas, calculations, and results, is entirely the responsibility of the authors, who vetted all modifications.

\appendix

\section{Quasi-Stable solutions}\label{app:quasi_aligned}

It was noticed in Ref.~\cite{Botella:2015yfa} that the requirement of RGE stability of the Alignment solution only leads to the five Types of NFC if one also enforces that the Alignment parameters, $d_i$, $u_i$, and $e_i$, are fixed constants, i.e., they do not run with the energy scale, $\mathcal{D}d_i = \mathcal{D}u_i = \mathcal{D}e_i = 0$. Hence, one can try to relax this requirement and allow the Alignment parameters to run with the energy scale. In this scenario, RGE stability of the Alignment solution is given by:
\begin{equation}
	\mathcal{D}\Gamma_i =\left( \mathcal{D}d_i \right) \Gamma_1 + d_i \mathcal{D}\Gamma_1,
\end{equation}
and similarly for the other fermion types. Thus, to guarantee the RGE stability, we only need to require that:
\begin{equation}
	\mathcal{D}\Gamma_i - d_i \mathcal{D}\Gamma_1 \propto \Gamma_1 \,.
	\label{eq:NHDM_QA_req}
\end{equation}

It is possible to show that this requirement leads to two different possibilities for the quark sector, while for the lepton sector \eq{eq:NHDM_QA_req} is automatically satisfied in the absence of right-handed neutrinos. The solutions for the quark sector are:
\begin{equation}
	(d_k^*-u_k)\sum_{l=1}^{N} d_l u_l = 0, \quad \text{or} \quad
	\Delta_1 \Delta_1^\dagger \Gamma_1 = \lambda_{\Gamma}\Gamma_1 \, \quad \text{and} \quad \, \Gamma_1 \Gamma_1^\dagger \Delta_1 = \lambda_{\Delta}\Delta_1\, ;
	\label{eq:NHDM_QS_cond}
\end{equation}
with $\lambda_{\Gamma}$ and $\lambda_{\Delta}$ general complex numbers. These solutions within the 2HDM were first presented in Ref.~\cite{Botella:2015yfa}, which focused on the second one. They found that it leads to a particular form for the quark Yukawa matrices, the democratic form:
\begin{equation}
	\Gamma_1 = c_1^d \Delta_1 = c_1^e \Omega \quad \Omega = \begin{pmatrix}
		1 & 1 & 1 \\
		1 & 1 & 1 \\
		1 & 1 & 1
	\end{pmatrix} \,,
\end{equation}
if one also requires agreement with the observed patterns of quark mass and mixing, with $c_1^d$ and $c_1^e$ general complex constants. Moreover, Ref.~\cite{Botella:2015yfa} stated that this solution could be realised by a $\mathbb{Z}_3\times\mathbb{Z}_3$ symmetry that, however, needs to be broken to provide masses to the first two generations of quarks.

On the other hand, the first solution leads to a structure similar to NFC only for the quark sector, while leaving the lepton sector untouched.
Nevertheless, when dealing with this solution, to remain consistent, one needs to check that the condition of \eq{eq:NHDM_QA_req} is not spoiled by the RGE evolution. In other words, one should check that:
\begin{align}
		&{(\mathcal{D} u_k)}^* = \mathcal{D} d_k \,, \text{for Type I-like solution} \quad \text{or} \quad
		\mathcal{D}\left(\sum_{l=1}^{N} d_l u_l\right) = 0 \,, \text{for Type II-like solution.}
		\label{eq:NHDM_QS_RGE_cond}
\end{align}
Ref.~\cite{Botella:2022rte} showed that the first condition is satisfied for the 2HDM, and we have verified that it is generalizable for any NHDM. In contrast, the second condition is not satisfied for any NHDM, meaning that the Type II-like solution is not stable. Moreover, requiring its stability with an aligned lepton scenario leads to the full Type II solution as described in Ref.~\cite{Ferreira_2010}.

Notwithstanding, it is not possible to conceive a $U(1)$-like symmetry that leads to the Type I structure in the quark sector without enforcing it in the lepton sector. In other words, the found stable solution is not protected by symmetry. Hence, it is not guaranteed that it won't be spoiled by higher-order corrections, such as the two-loop RGE. This is the reason for the name of Quasi-Stable solutions.  

\subsection{RGE stability of the Quasi-Aligned Solutions}

From \eqs{eq:NHDM_Gamma_RGE}{eq:NHDM_Delta_RGE} and with the Alignment condition of \eq{eq:NHDM_Align_cond} applied only to the quark sector, we can derive the following:
\begin{align}
    \begin{aligned}
    \mathcal{D}\Gamma_k - d_k \mathcal{D}\Gamma_1 = 
    &\sum_{l=1}^{N}\left[ 3(u_k^*-d_k)u_l d_l\mathrm{tr}\left(\Delta_1^\dagger\Delta_1\right) + \mathrm{tr}\left( (\Pi_k-d_k\Pi_1)\Pi_l^\dagger d_l \right)  \right]\Gamma_1 \\
    &- 2 (u_k^*-d_k)\sum_{l=1}^{N} u_l d_l \Delta_1\Delta_1^\dagger\Gamma_1 \,,
    \end{aligned}
\end{align}
\begin{align}
    \begin{aligned}
    \mathcal{D}\Delta_k - u_k \mathcal{D}\Delta_1 = 
    &\sum_{l=1}^{N}\left[ 3(d_k^*-u_k)u_l d_l\mathrm{tr}\left(\Gamma_1^\dagger\Gamma_1\right) + \mathrm{tr}\left( (\Pi_k^\dagger-u_k\Pi_1^\dagger)\Pi_l u_l \right)  \right]\Delta_1 \\
    &- 2 (d_k^*-u_k)\sum_{l=1}^{N} u_l d_l \Gamma_1\Gamma_1^\dagger\Delta_1 \, .
    \end{aligned}
\end{align}
From these, we see that the first condition of \eq{eq:NHDM_QS_cond} nullifies the second term of the r.h.s., rendering the necessary condition of \eq{eq:NHDM_QA_req} satisfied. Moreover, it also cancels the first term of the first sum. This leaves the following RGE for the alignment parameters:
\begin{equation}
    \mathcal{D}d_k = \sum_{l=1}^{N} \mathrm{tr}\left( (\Pi_k-d_k\Pi_1)\Pi_l^\dagger d_l \right) \,,
    \quad
    \mathcal{D}u_k = \sum_{l=1}^{N} \mathrm{tr}\left( (\Pi_k^\dagger-u_k\Pi_1^\dagger)\Pi_l u_l \right) \,.
\end{equation}
With these, we can verify if the Quasi-Aligned conditions are not spoiled by the RGE running, i.e., if the conditions of \eq{eq:NHDM_QS_RGE_cond} are satisfied.

For the Type I-like solution, we have that, using $u_k^*=d_k$:
\begin{align}
    \begin{aligned}
        \mathcal{D}(u_k^*) = {\left(\mathcal{D}u_k\right)}^* &= 
        {\left(\sum_{l=1}^{N} \mathrm{tr}\left( (\Pi_k^\dagger-u_k\Pi_1^\dagger)\Pi_l u_l \right)\right)}^* =
        \sum_{l=1}^{N} \mathrm{tr}\left( u_l^*\Pi_l^\dagger(\Pi_k-u_k^*\Pi_1)  \right)  \\
        &=\sum_{l=1}^{N} \mathrm{tr}\left( (\Pi_k-d_k\Pi_1)d_l\Pi_l^\dagger  \right) =
        \mathcal{D}d_k \,,
    \end{aligned}
\end{align}
where in the last step we have used the cyclic property of the trace. This calculation shows that the Quasi-Aligned Type-I like solution is stable under the RGE running.

As for the Type II-like solution, we have that:
\begin{align}
    \begin{aligned}
        \mathcal{D}\left(\sum_{l=1}^{N}u_l d_l\right) &= \sum_{l=1}^{N} \left( u_l \mathcal{D}d_l + d_l \mathcal{D}u_l \right) =
        \sum_{l=1}^{N}\sum_{j=1}^{N} d_l \mathrm{tr}\left( (\Pi_l^\dagger-u_l\Pi_1^\dagger)\Pi_j u_j \right) + u_l \mathrm{tr}\left( (\Pi_l-d_l\Pi_1)\Pi_j^\dagger d_j \right)\\
        &= \mathrm{tr}\left(\sum_{l,j=1}^{N} d_l u_j \Pi_l^\dagger \Pi_j - d_l u_j u_l \Pi_1^\dagger \Pi_j + u_l d_j \Pi_l \Pi_j^\dagger - u_l d_l d_j \Pi_1 \Pi_j^\dagger\right) \\
        &= 2 \sum_{l,j=1}^{N} d_l \mathrm{tr}\left(\Pi_l^\dagger \Pi_j\right) u_j \, ,
    \end{aligned}
\end{align}
where in the last step we used the condition $\sum_{l=1}^{N} d_l u_l = 0$ that nullifies the second and fourth terms and interchanged $l\leftrightarrow j$ in the third term combined with the cyclic property of the trace to show that it is equal to the first one.
Thus, we conclude that, without further assumptions, the Quasi-Aligned Type II-like solution is not stable under the RGE running.
Moreover, if we require the stability of the Type II-like solution with an aligned lepton sector, we arrive at:
\begin{align}
    \begin{aligned}
    \sum_{i,j=1}^{N} d_l u_j \mathrm{tr}\left(\Pi_l^\dagger \Pi_j\right) =  0 \implies
    \sum_{i,j=1}^{N} d_l e_l^* u_j e_j \mathrm{tr}\left(\Pi_1^\dagger \Pi_1\right) =  0 \implies
    \left(\sum_{l=1}^{N}d_l e_l^*\right)\left(\sum_{j=1}^{N}u_j e_j\right) = 0 \,.   
    \end{aligned}
\end{align} 
The solutions to this equation correspond to the remaining conditions to fully enforce NFC, meaning that they lead to the full Type II, Type Y or Type Z models.

\section{Computational Workflow applied for the 2HDM with Aligned Yukawas}\label{app:workflow}

\definecolor{boxfill}{HTML}{FFF9EE}
\definecolor{topcolor}{HTML}{ADB3FF}
\definecolor{bottomcolor}{HTML}{E4ADFF}
\definecolor{toplabelcolor}{HTML}{2E3CFF}
\definecolor{bottomlabelcolor}{HTML}{B92EFF}

\tikzset{
  box/.style={
    draw,
    fill=boxfill,
    inner sep=7pt,
    text width=340pt,
    align=left
  },
  region/.style={
    line width = 1.2pt,
    inner sep=15pt   % padding between the contained nodes and the rectangle
  }
}

\begin{figure}[htbp]
\centering
\scalebox{0.76}{
\begin{tikzpicture}
  \node[box] (node1) at (0,0) {\textbf{Parameter Space}
    \begin{itemize}
      \item[$\bigstar$] Draw $d_i$, $u_i$ and $e_i$ from a logarithmic distribution;
      \item[$\bigstar$] Draw $\psi_f$, $\theta_{ij}$, $\delta$, $g$, $g^\prime$ and $g_s$ from a uniform distribution;
      \item[$\bullet$] Initialise the Yukawa matrices employing \eqref{eq:A2HDM_Parameter_space};
    \end{itemize}};

  \node[box] (node2) at (0,-4) {\textbf{RGE running}
    \begin{itemize}
      \item[$\bullet$] Solve RGE numerically from $\Lambda=10^{19}$ GeV to $m_Z$;
      \item[$\bullet$] Inspect for Landau Poles by monitoring the convergence of the RGE.
    \end{itemize}};

  \node[box] (node3) at (0,-8) {\textbf{Masses and CKM}
    \begin{itemize}
      \item[$\bullet$] Construct the $H_u$ and $H_d$ matrices and extract their eigenvalues;
      \item[$\bullet$] Compute the fermion masses using those eigenvalues;
      \item[$\bullet$] Extract $V_{CKM}$ and calculate $s_{ij}$ and $\delta$.
    \end{itemize}};

  \node[box] (node4) at (0,-12) {\textbf{Experimental Constraints}
    \begin{itemize}
      \item[$\bigstar$] Compare with the masses at $m_Z$ from Ref.~\cite{Huang_2021};
      \item[$\bigstar$] Compare the CKM parameters with PDG~\cite{ParticleDataGroup:2026mpi};
      \item[$\bigstar$] Require a $2\sigma$ agreement.
    \end{itemize}};

  % legend (outside the rectangles)
  \node (legend) at (0,-14.5) {$\bigstar$ \textbf{Machine Learning Step}\qquad$\bullet$ \textbf{Black-Box Step}};

  % rectangles computed from their contents
  % top: only node1; bottom: node3 and node4 (node2 and the legend stay outside)
  \node[region, draw=topcolor, fit=(node1)] (rectTop) {};
  \node[region, draw=bottomcolor, fit=(node3)(node4)] (rectBottom) {};

  % labels attached to the top-right corner of each rectangle
  \node[text=toplabelcolor, node font=\large\itshape, anchor=south east]
    at (rectTop.north east) {$\mu=\Lambda$};
  \node[text=bottomlabelcolor, node font=\large\itshape, anchor=south east]
    at (rectBottom.north east) {$\mu=m_Z$};

  % arrows last, so they are drawn on top of the rectangles
  \draw[-Stealth, very thick] (node1.south) -- (node2.north);
  \draw[-Latex, very thick]   (node2.south) -- (node3.north);
  \draw[-Latex, very thick]   (node3.south) -- (node4.north);
\end{tikzpicture}
}
\caption{Computational workflow used to generate aligned Yukawa matrices at the high energy scale, $\Lambda=10^{19}$ GeV, that reproduce the experimental fermion masses and CKM parameters at $m_Z$.The items with $\bigstar$ represent actions performed inside the ML algorithm, while the ones with $\bullet$ comprise our model-specific code.}\label{fig:computational_workflow}
\end{figure}
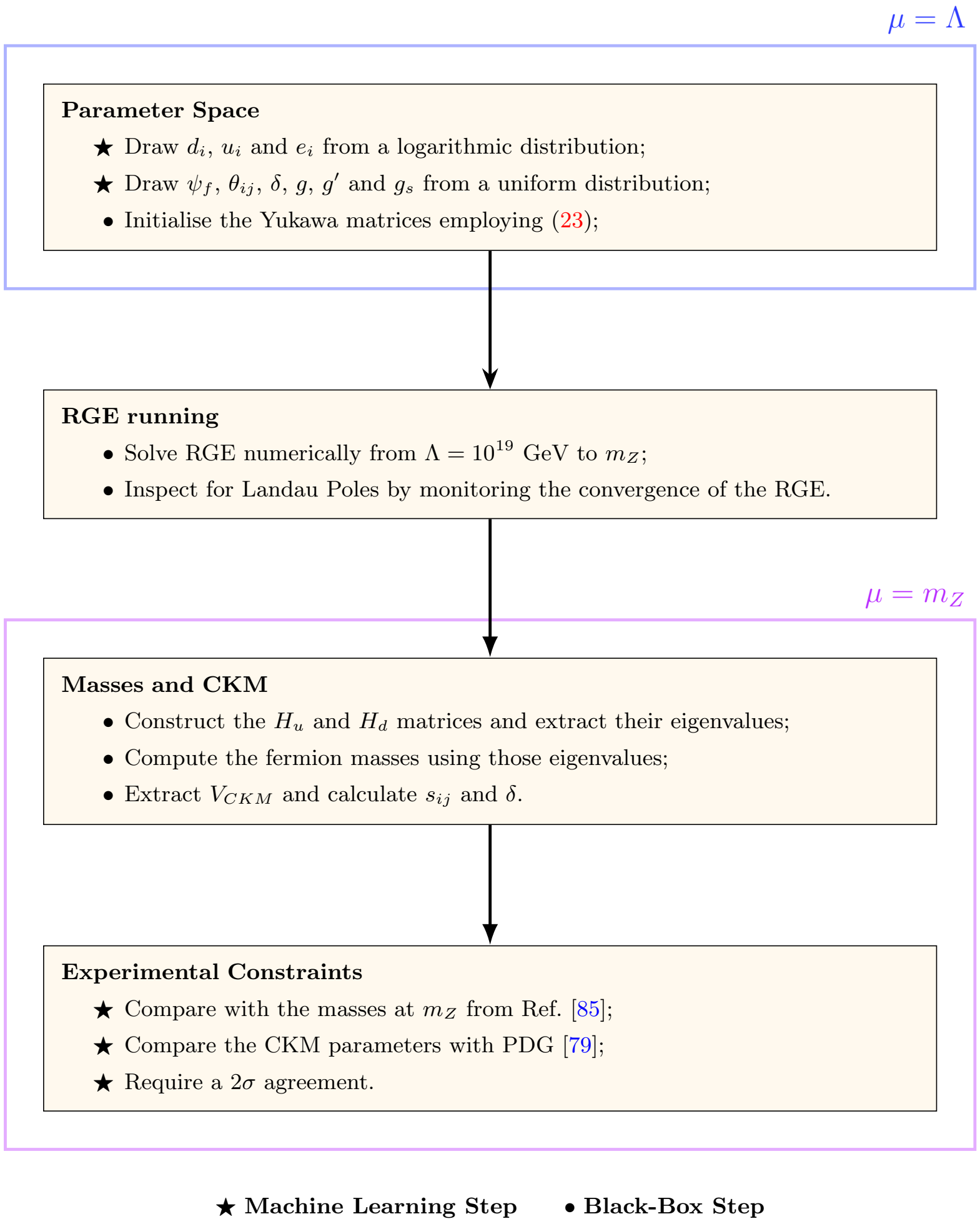

\section{Impact of the fermion masses on the alignment parameters}\label{app:2HDMAY_free_masses}

With the goal of understanding the origin of the upper limits on the alignment parameters imposed at $\Lambda=10^{19}$ GeV, we performed a set of scans without enforcing the quark masses at $m_Z$ to their experimental values, considering only one generation of fermions.
This means that we only required the absence of Landau Poles and perturbativity of the Yukawa couplings. 
We chose to work with only one generation as it constitutes a simpler environment, reduced to six free parameters and three constraints, compared with the sixteen free parameters and thirteen constraints of the full three-generation set-up. 

Thus, we adapted a version of our Down approach to work with only one generation, which we choose to be the third.
The main differences between the full set-up and the one-generation scenario are the absence of the CKM matrix, as the Yukawa matrices have been reduced to real numbers\footnote{In general, the Yukawa couplings would be c-numbers; however, when working with only one or two generations of fermions, we can re-absorb all Yukawa phases into the fermionic fields, rendering the Yukawa couplings real numbers.}, and hence we are dealing with 6 coupled differential equations instead of $6\times2\times9=108$. Moreover, the gauge couplings' RGEs also need to be updated to:
\begin{align}
    \mathcal{D}g_s = -\frac{29}{3}g_s^3 \,, \quad
    \mathcal{D}g = -\frac{17}{3}g^3 \,, \quad
    \mathcal{D}g' = \frac{23}{9}g'^3 \,,
\end{align}
as the number of fermions has been reduced.

\begin{figure}[htb]
  \centering
  \begin{tabular}{cc}
    \includegraphics[width=0.4\textwidth]{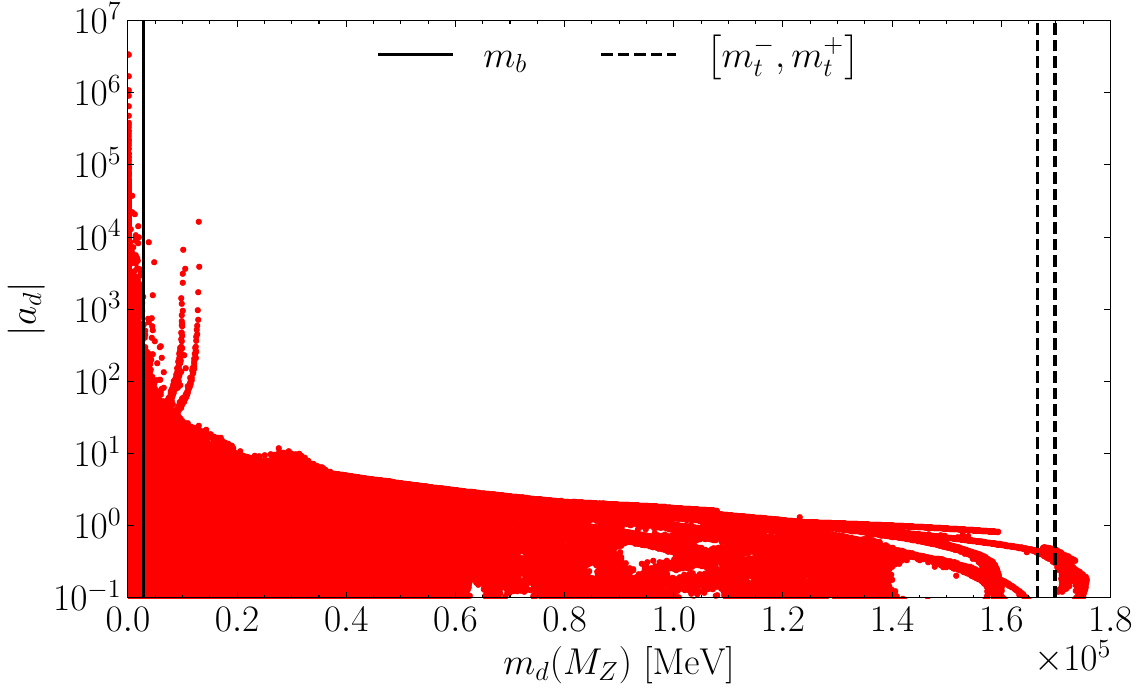}
    &
    \includegraphics[width=0.4\textwidth]{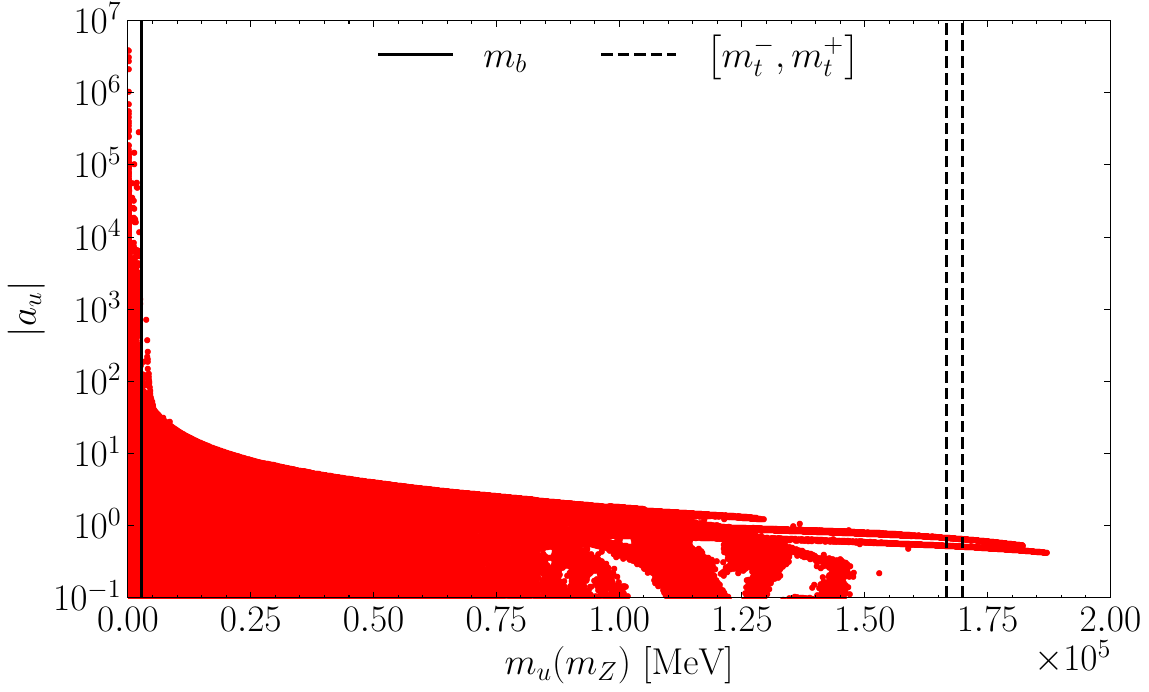}
  \end{tabular}
  \caption{Viable absolute values for the alignment parameters at the $\Lambda$ scale as a function of the corresponding generated mass at $m_Z$. The left plot shows the down pair, $|a_d|-m_d$, and the right plot shows the up pair, $|a_u|-m_u$. The solid line denotes the mass of the bottom quark, and the dashed lines designate the $2\sigma$ interval of the top quark mass at $m_Z$
  These points are a result of a scan where only the absence of Landau Poles, perturbativity and the $\tau$ lepton mass were required. Contains scans with focus on $|a_{d/u}|$ and $m_{d/u}$.}\label{fig:2HDMAY_FM_equalpairs}
\end{figure}

\begin{figure}[htb]
  \centering
  \begin{tabular}{cc}
    \includegraphics[width=0.4\textwidth]{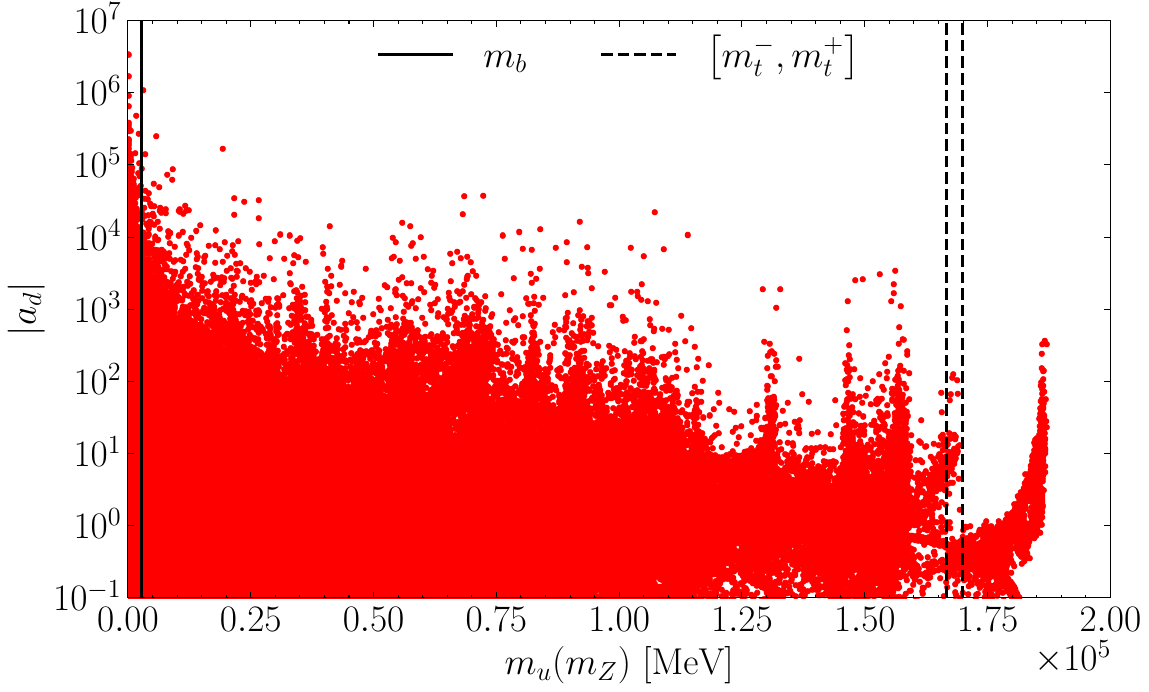}
    &
    \includegraphics[width=0.4\textwidth]{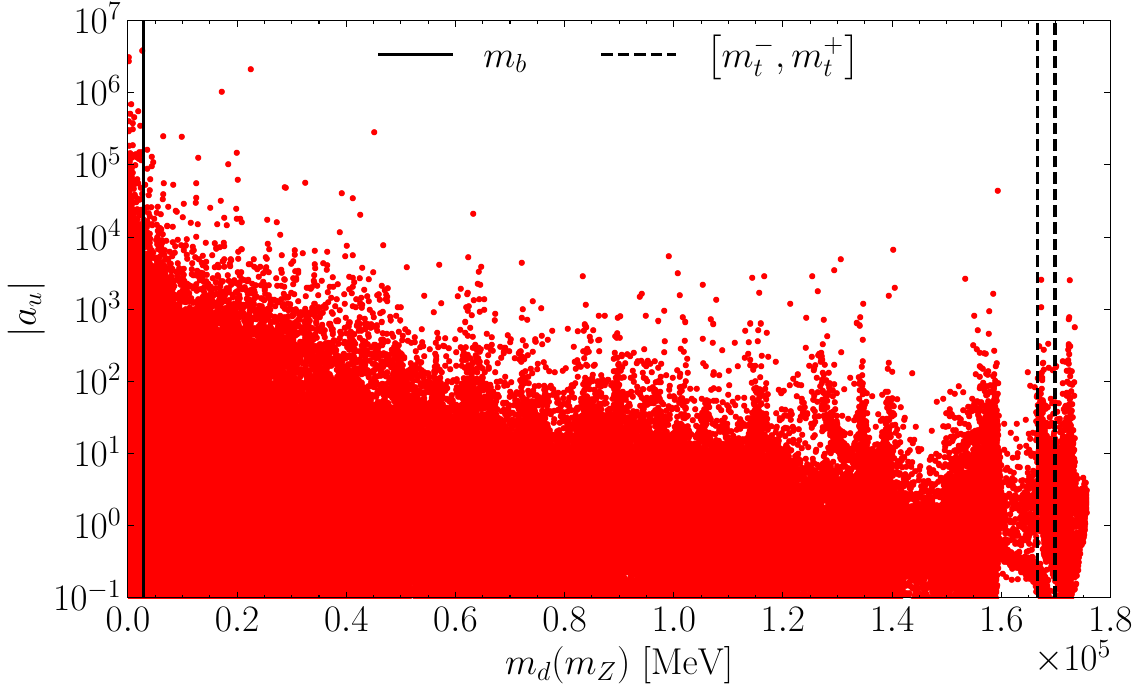}
  \end{tabular}
  \caption{Viable absolute values for the alignment parameters at the $\Lambda$ scale as a function of the mismatched generated mass at $m_Z$. The left plot shows the pair $|a_d|-m_u$, while the right plot shows the $|a_u|-m_d$ pair. The solid line denotes the mass of the bottom quark, and the dashed lines designate the $2\sigma$ interval of the top quark mass at $m_Z$. These points are a result of a scan where only the absence of Landau Poles, perturbativity and the $\tau$ lepton mass were required. Contains scans with focus on $|a_{d/u}|$ and $m_{d/u}$.}\label{fig:2HDMAY_FM_differentpairs}
\end{figure}

We performed three different scans: one with the bottom and $\tau$ masses fixed while the top mass was free, another where we switched the free mass to the bottom and fixed the top and $\tau$ masses, and a last one where only the $\tau$ mass was fixed. In each run, we applied the novelty reward to the free masses and the corresponding alignment parameters. 
The results for the latter scan are shown in Figs.~\ref{fig:2HDMAY_FM_equalpairs} and~\ref{fig:2HDMAY_FM_differentpairs}. The plots for the first two are omitted as they mimic the corresponding ones in Fig.~\ref{fig:2HDMAY_FM_equalpairs}.
From the plots of Fig.~\ref{fig:2HDMAY_FM_differentpairs}, which show the alignment parameters as a function of the mass of the mismatched sector, we can verify that the upper bound on the absolute value of the alignment parameters is not significantly affected by the mass of the mismatched sector.
On the other hand, the plots of Fig.~\ref{fig:2HDMAY_FM_equalpairs} showcase the alignment parameters as a function of the corresponding mass, where we see a clear strong dependence of the upper limit on the corresponding mass. On top of that, from the solid line, which denotes the mass of the bottom quark at $m_Z$, and the dashed lines, which designate the $2\sigma$ interval of the top quark mass at $m_Z$, we see that the top mass zone drags the upper limit of the corresponding alignment parameter down to $\mathcal{O}(1)$, while in the zone of the bottom mass, the absolute value of the alignment parameter can reach $\mathcal{O}(10^4)$, with no well-defined upper limit.
This indicates that the upper limit we found for the alignment parameters is mainly driven by their corresponding fermion masses, and that the large value of the top quark Yukawa coupling at $m_Z$ is the reason for the precise upper limit of the alignment parameter $|a_u|$, while the small value of the bottom quark Yukawa coupling at $m_Z$ allows for a very large value of the alignment parameter $|a_d|$.

%%%%%%%%%%%%%%%%%%%%%%%%%%%%%%%%%%%%%%%%%%%%%%%%%%%%%%%%%%%%%%%%%%%
%%%%%%%%%%%%%%%%%   References %%%%%%%%%%%%%%%%%%%%%%%%%%%%%%%%%%%%
%%%%%%%%%%%%%%%%%%%%%%%%%%%%%%%%%%%%%%%%%%%%%%%%%%%%%%%%%%%%%%%%%%%
\bibliographystyle{JHEP}
%\bibliography{BFB.bib}
\bibliography{Bibliography}

@article{Braeuninger:2010td,
    author = "Braeuninger, Carolin B. and Ibarra, Alejandro and Simonetto, Cristoforo",
    title = "{Radiatively induced flavour violation in the general two-Higgs doublet model with Yukawa alignment}",
    eprint = "1005.5706",
    archivePrefix = "arXiv",
    primaryClass = "hep-ph",
    reportNumber = "TUM-HEP-762-10, MPP-2010-68",
    doi = "10.1016/j.physletb.2010.07.039",
    journal = "Phys. Lett. B",
    volume = "692",
    pages = "189--195",
    year = "2010"
}

@article{Gori:2017qwg,
    author = "Gori, Stefania and Haber, Howard E. and Santos, Edward",
    title = "{High scale flavor alignment in two-Higgs doublet models and its phenomenology}",
    eprint = "1703.05873",
    archivePrefix = "arXiv",
    primaryClass = "hep-ph",
    doi = "10.1007/JHEP06(2017)110",
    journal = "JHEP",
    volume = "06",
    pages = "110",
    year = "2017"
}

@article{Branco_2012,
   title={Theory and phenomenology of two-Higgs-doublet models},
   volume={516},
   ISSN={0370-1573},
   url={http://dx.doi.org/10.1016/j.physrep.2012.02.002},
   DOI={10.1016/j.physrep.2012.02.002},
   number={1-2},
   journal={Physics Reports},
   publisher={Elsevier BV},
   author={Branco, G.C. and Ferreira, P.M. and Lavoura, L. and Rebelo, M.N. and Sher, Marc and Silva, João P.},
   year={2012},
   month=Jul, 
   pages={1–102} }

@article{ParticleDataGroup:2026mpi,
    author = "Takahashi, F. and others",
    collaboration = "Particle Data Group",
    title = "{Review of Particle Physics}",
    doi = "10.1142/s0217751x26300115",
    journal = "Int. J. Mod. Phys. A",
    volume = "41",
    number = "22",
    pages = "2630011",
    year = "2026"
}

@article{BRANCO1988123,
title = {Rephasing-invariant parametrization of the quark mixing matrix},
journal = {Physics Letters B},
volume = {208},
number = {1},
pages = {123-130},
year = {1988},
issn = {0370-2693},
doi = {https://doi.org/10.1016/0370-2693(88)91216-6},
url = {https://www.sciencedirect.com/science/article/pii/0370269388912166},
author = {G.C. Branco and L. Lavoura}
}

@misc{yang2026directevaluationcpphase,
      title={Direct Evaluation of CP Phase of CKM matrix, General Perturbative Expansion and Relations with Unitarity Triangles}, 
      author={Masaki J. S. Yang},
      year={2026},
      eprint={2508.02058},
      archivePrefix={arXiv},
      primaryClass={hep-ph},
      url={https://arxiv.org/abs/2508.02058}, 
}

@article{Huang_2021,
   title={Precise values of running quark and lepton masses in the standard model},
   volume={103},
   ISSN={2470-0029},
   url={http://dx.doi.org/10.1103/PhysRevD.103.016010},
   DOI={10.1103/physrevd.103.016010},
   number={1},
   journal={Physical Review D},
   publisher={American Physical Society (APS)},
   author={Huang, Guo-yuan and Zhou, Shun},
   year={2021},
   month=Jan }

@article{Bento:2023owf,
    author = "Bento, Miguel P. and Silva, Joao P. and Trautner, Andreas",
    title = "{The basis invariant flavor puzzle}",
    eprint = "2308.00019",
    archivePrefix = "arXiv",
    primaryClass = "hep-ph",
    doi = "10.1007/JHEP01(2024)024",
    journal = "JHEP",
    volume = "01",
    pages = "024",
    year = "2024"
}

@article{Babu:1987im,
    author = "Babu, K. S.",
    title = "{Renormalization Group Analysis of the {Kobayashi-Maskawa} Matrix}",
    reportNumber = "UR-975, ER13065-466",
    doi = "10.1007/BF01561056",
    journal = "Z. Phys. C",
    volume = "35",
    pages = "69",
    year = "1987"
}

@article{Bijnens_2012,
   title={Constraining general two Higgs doublet models by the evolution of Yukawa couplings},
   volume={2012},
   ISSN={1029-8479},
   url={http://dx.doi.org/10.1007/JHEP05(2012)118},
   DOI={10.1007/jhep05(2012)118},
   number={5},
   journal={Journal of High Energy Physics},
   publisher={Springer Science and Business Media LLC},
   author={Bijnens, Johan and Lu, Jie and Rathsman, Johan},
   year={2012},
   month=May }

@article{Penuelas:2017ikk,
    author = "Pe{\~n}uelas, Ana and Pich, Antonio",
    title = "{Flavour alignment in multi-Higgs-doublet models}",
    eprint = "1710.02040",
    archivePrefix = "arXiv",
    primaryClass = "hep-ph",
    reportNumber = "IFIC-17-32, FTUV-17-1005",
    doi = "10.1007/JHEP12(2017)084",
    journal = "JHEP",
    volume = "12",
    pages = "084",
    year = "2017"
}

@article{Botella:2015yfa,
    author = "Botella, F. J. and Branco, G. C. and Coutinho, Ant{\'o}nio M. and Rebelo, M. N. and Silva-Marcos, J. I.",
    title = "{Natural Quasi-Alignment with two Higgs Doublets and RGE Stability}",
    eprint = "1501.07435",
    archivePrefix = "arXiv",
    primaryClass = "hep-ph",
    reportNumber = "CERN-PH-TH-2015-012",
    doi = "10.1140/epjc/s10052-015-3487-5",
    journal = "Eur. Phys. J. C",
    volume = "75",
    pages = "286",
    year = "2015"
}

@article{Jung_2010,
   title={Charged-Higgs phenomenology in the aligned two-Higgs-doublet model},
   volume={2010},
   ISSN={1029-8479},
   url={http://dx.doi.org/10.1007/JHEP11(2010)003},
   DOI={10.1007/jhep11(2010)003},
   number={11},
   journal={Journal of High Energy Physics},
   publisher={Springer Science and Business Media LLC},
   author={Jung, Martin and Pich, Antonio and Tuzón, Paula},
   year={2010},
   month=Nov }

@article{Botella:2020xzf,
    author = "Botella, Francisco J. and Cornet-Gomez, Fernando and Nebot, Miguel",
    title = "{Electron and muon $g-2$ anomalies in general flavour conserving two Higgs doublets models}",
    eprint = "2006.01934",
    archivePrefix = "arXiv",
    primaryClass = "hep-ph",
    reportNumber = "IFIC/20-24, CFTP/20-007",
    doi = "10.1103/PhysRevD.102.035023",
    journal = "Phys. Rev. D",
    volume = "102",
    number = "3",
    pages = "035023",
    year = "2020"
}

@article{Botella:2022rte,
    author = "Botella, Francisco J. and Cornet-Gomez, Fernando and Mir{\'o}, Carlos and Nebot, Miguel",
    title = "{Muon and electron $g-2$ anomalies in a flavor conserving 2HDM with an oblique view on the CDF $M_W$ value}",
    eprint = "2205.01115",
    archivePrefix = "arXiv",
    primaryClass = "hep-ph",
    reportNumber = "IFIC/22-17",
    doi = "10.1140/epjc/s10052-022-10893-x",
    journal = "Eur. Phys. J. C",
    volume = "82",
    pages = "915",
    year = "2022"
}

@article{BotellaOlcina:2020kvb,
    author = "Botella Olcina, Francisco Jose and Cornet-Gomez, Fernando and Nebot, Miguel",
    title = "{(g-2)l in the General Flavour Conserving 2HDM}",
    doi = "10.22323/1.376.0038",
    journal = "PoS",
    volume = "CORFU2019",
    pages = "038",
    year = "2020"
}

@article{Crivellin:2013wna,
    author = "Crivellin, Andreas and Kokulu, Ahmet and Greub, Christoph",
    title = "{Flavor-phenomenology of two-Higgs-doublet models with generic Yukawa structure}",
    eprint = "1303.5877",
    archivePrefix = "arXiv",
    primaryClass = "hep-ph",
    doi = "10.1103/PhysRevD.87.094031",
    journal = "Phys. Rev. D",
    volume = "87",
    number = "9",
    pages = "094031",
    year = "2013"
}

@article{Enomoto:2015wbn,
    author = "Enomoto, Tetsuya and Watanabe, Ryoutaro",
    title = "{Flavor constraints on the Two Higgs Doublet Models of Z$_{2}$ symmetric and aligned types}",
    eprint = "1511.05066",
    archivePrefix = "arXiv",
    primaryClass = "hep-ph",
    reportNumber = "OU-HET-882, CTPU-15-17",
    doi = "10.1007/JHEP05(2016)002",
    journal = "JHEP",
    volume = "05",
    pages = "002",
    year = "2016"
}

@article{Gait_n_2016,
  title = {Rare top decay $t\ensuremath{\rightarrow}c\ensuremath{\gamma}$ with flavor changing neutral scalar interactions in two Higgs doublet model},
  author = {Gait{\'a}n, R. and Montes de Oca, J. H. and Garc{\'e}s, E. A. and Martinez, R.},
  journal = {Phys. Rev. D},
  volume = {94},
  issue = {9},
  pages = {094038},
  numpages = {9},
  year = {2016},
  month = Nov,
  publisher = {American Physical Society},
  doi = {10.1103/PhysRevD.94.094038},
  url = {https://link.aps.org/doi/10.1103/PhysRevD.94.094038}
}

@article{Altunkaynak_2015,
   title={Flavor changing heavy Higgs interactions at the LHC},
   volume={751},
   ISSN={0370-2693},
   url={http://dx.doi.org/10.1016/j.physletb.2015.10.024},
   DOI={10.1016/j.physletb.2015.10.024},
   journal={Physics Letters B},
   publisher={Elsevier BV},
   author={Altunkaynak, Baris and Hou, Wei-Shu and Kao, Chung and Kohda, Masaya and McCoy, Brent},
   year={2015},
   month=Dec, pages={135–142} }

@article{Kim_2015,
   title={Exploring top quark FCNC within 2HDM type III in association with flavor physics},
   volume={2015},
   ISSN={1029-8479},
   url={http://dx.doi.org/10.1007/JHEP12(2015)038},
   DOI={10.1007/jhep12(2015)038},
   number={12},
   journal={Journal of High Energy Physics},
   publisher={Springer Science and Business Media LLC},
   author={Kim, C. S. and Yoon, Yeo Woong and Yuan, Xing-Bo},
   year={2015},
   month=Dec, pages={1–30} }

@article{Benbrik_2016,
  title = {$h,\text{ }Z\ensuremath{\rightarrow}{\ensuremath{\ell}}_{i}{\overline{\ensuremath{\ell}}}_{j}$, $\mathrm{\ensuremath{\Delta}}{a}_{\ensuremath{\mu}}$, $\ensuremath{\tau}\ensuremath{\rightarrow}(3\ensuremath{\mu},\text{ }\ensuremath{\mu}\ensuremath{\gamma})$ in generic two-Higgs-doublet models},
  author = {Benbrik, R. and Chen, Chuan-Hung and Nomura, Takaaki},
  journal = {Phys. Rev. D},
  volume = {93},
  issue = {9},
  pages = {095004},
  numpages = {12},
  year = {2016},
  month = May,
  publisher = {American Physical Society},
  doi = {10.1103/PhysRevD.93.095004},
  url = {https://link.aps.org/doi/10.1103/PhysRevD.93.095004}
}

@article{Cho:2017jym,
    author = "Cho, Natthawin and Li, Xin-qiang and Su, Fang and Zhang, Xin",
    title = "{$K^0-\overline{K}^0$ mixing in the minimal flavor-violating two-Higgs-doublet models}",
    eprint = "1705.07638",
    archivePrefix = "arXiv",
    primaryClass = "hep-ph",
    doi = "10.1155/2017/2863647",
    journal = "Adv. High Energy Phys.",
    volume = "2017",
    pages = "2863647",
    year = "2017"
}

@article{Gori:2017tvg,
    author = "Gori, Stefania and Grojean, Christophe and Juste, Aurelio and Paul, Ayan",
    title = "{Heavy Higgs Searches: Flavour Matters}",
    eprint = "1710.03752",
    archivePrefix = "arXiv",
    primaryClass = "hep-ph",
    reportNumber = "DESY-17-103",
    doi = "10.1007/JHEP01(2018)108",
    journal = "JHEP",
    volume = "01",
    pages = "108",
    year = "2018"
}

@article{DelleRose:2019ukt,
    author = "Delle Rose, Luigi and Khalil, Shaaban and King, Simon J. D. and Moretti, Stefano",
    title = "{$R_K$ and $R_{K^*}$ in an Aligned 2HDM with Right-Handed Neutrinos}",
    eprint = "1903.11146",
    archivePrefix = "arXiv",
    primaryClass = "hep-ph",
    doi = "10.1103/PhysRevD.101.115009",
    journal = "Phys. Rev. D",
    volume = "101",
    number = "11",
    pages = "115009",
    year = "2020"
}

@article{Egana-Ugrinovic:2019dqu,
    author = "Egana-Ugrinovic, Daniel and Homiller, Samuel and Meade, Patrick Roddy",
    title = "{Higgs bosons with large couplings to light quarks}",
    eprint = "1908.11376",
    archivePrefix = "arXiv",
    primaryClass = "hep-ph",
    reportNumber = "YITP-SB-19-25",
    doi = "10.1103/PhysRevD.100.115041",
    journal = "Phys. Rev. D",
    volume = "100",
    number = "11",
    pages = "115041",
    year = "2019"
}

@article{Wang:2020kov,
    author = "Wang, Shuai-Wei",
    title = "{Probing the effects of some new physics models in $B_s \to D_s\tau \bar \nu$ decay}",
    doi = "10.1016/j.nuclphysb.2020.114997",
    journal = "Nucl. Phys. B",
    volume = "954",
    pages = "114997",
    year = "2020"
}

@article{Sher:2022aaa,
    author = "Sher, Marc",
    title = "{Flavor-changing neutral currents in the Higgs sector}",
    eprint = "2207.06771",
    archivePrefix = "arXiv",
    primaryClass = "hep-ph",
    doi = "10.1142/S0217732322300117",
    journal = "Mod. Phys. Lett. A",
    volume = "37",
    number = "22",
    pages = "2230011",
    year = "2022"
}

@article{Bernal:2023aai,
    author = "Bernal, Nicol{\'a}s and Losada, Marta and Nir, Yosef and Shpilman, Yogev",
    title = "{The flavor of a light charged Higgs}",
    eprint = "2307.11813",
    archivePrefix = "arXiv",
    primaryClass = "hep-ph",
    doi = "10.1007/JHEP10(2023)078",
    journal = "JHEP",
    volume = "10",
    pages = "078",
    year = "2023"
}

@article{Chiang:2017etj,
    author = "Chiang, Cheng-Wei and He, Xiao-Gang and Ye, Fang and Yuan, Xing-Bo",
    title = "{Constraints and Implications on Higgs FCNC Couplings from Precision Measurement of $B_s \to \mu^+\mu^-$ Decay}",
    eprint = "1703.06289",
    archivePrefix = "arXiv",
    primaryClass = "hep-ph",
    reportNumber = "NCTS-PH1704",
    doi = "10.1103/PhysRevD.96.035032",
    journal = "Phys. Rev. D",
    volume = "96",
    number = "3",
    pages = "035032",
    year = "2017"
}

@article{Pich_2010,
   title={Flavour constraints on multi-Higgs-doublet models: Yukawa alignment},
   volume={209},
   ISSN={0920-5632},
   url={http://dx.doi.org/10.1016/j.nuclphysbps.2010.12.030},
   DOI={10.1016/j.nuclphysbps.2010.12.030},
   number={1},
   journal={Nuclear Physics B - Proceedings Supplements},
   publisher={Elsevier BV},
   author={Pich, A.},
   year={2010},
   month=Dec, pages={182–187} }

@article{Wang:2013sha,
    author = "Wang, Lei and Han, Xiao-Fang",
    title = "{Status of the aligned two-Higgs-doublet model confronted with the Higgs data}",
    eprint = "1312.4759",
    archivePrefix = "arXiv",
    primaryClass = "hep-ph",
    doi = "10.1007/JHEP04(2014)128",
    journal = "JHEP",
    volume = "04",
    pages = "128",
    year = "2014"
}

@article{Ferreira:2015rha,
    author = "Ferreira, Pedro and Haber, Howard E. and Santos, Edward",
    title = "{Preserving the validity of the Two-Higgs Doublet Model up to the Planck scale}",
    eprint = "1505.04001",
    archivePrefix = "arXiv",
    primaryClass = "hep-ph",
    reportNumber = "SCIPP-15-07, SCIPP-15/07",
    doi = "10.1103/PhysRevD.92.033003",
    journal = "Phys. Rev. D",
    volume = "92",
    pages = "033003",
    year = "2015",
    note = "[Erratum: Phys.Rev.D 94, 059903 (2016)]"
}

@article{Eberhardt:2020dat,
    author = "Eberhardt, Otto and Mart{\'\i}nez, Ana Pe{\~n}uelas and Pich, Antonio",
    title = "{Global fits in the Aligned Two-Higgs-Doublet model}",
    eprint = "2012.09200",
    archivePrefix = "arXiv",
    primaryClass = "hep-ph",
    reportNumber = "IFIC/20-53, MITP-20-082",
    doi = "10.1007/JHEP05(2021)005",
    journal = "JHEP",
    volume = "05",
    pages = "005",
    year = "2021"
}

@article{Wang:2021zfp,
    author = "Wang, Shuai-Wei",
    title = "{Study of $B_{s}\to D_{s}^{*} \tau \bar {\nu }$ Decay in the Aligned Two-Higgs-Doublet Model and Vector Leptoquark Model}",
    doi = "10.1007/s10773-021-04821-0",
    journal = "Int. J. Theor. Phys.",
    volume = "60",
    number = "9",
    pages = "3225--3233",
    year = "2021"
}

@article{Lee:2021oaj,
    author = "Lee, Jae Sik and Park, Jubin",
    title = "{Yukawa alignment revisited in the Higgs basis}",
    eprint = "2110.03908",
    archivePrefix = "arXiv",
    primaryClass = "hep-ph",
    reportNumber = "IUEP-HEP-21-02",
    doi = "10.1103/PhysRevD.106.015023",
    journal = "Phys. Rev. D",
    volume = "106",
    number = "1",
    pages = "015023",
    year = "2022"
}

@article{Enomoto:2021dkl,
    author = "Enomoto, Kazuki and Kanemura, Shinya and Mura, Yushi",
    title = "{Electroweak baryogenesis in aligned two Higgs doublet models}",
    eprint = "2111.13079",
    archivePrefix = "arXiv",
    primaryClass = "hep-ph",
    reportNumber = "OU-HET-1114",
    doi = "10.1007/JHEP01(2022)104",
    journal = "JHEP",
    volume = "01",
    pages = "104",
    year = "2022"
}

@article{Karan:2023kyj,
    author = "Karan, Anirban and Miralles, V{\'\i}ctor and Pich, Antonio",
    title = "{Updated global fit of the aligned two-Higgs-doublet model with heavy scalars}",
    eprint = "2307.15419",
    archivePrefix = "arXiv",
    primaryClass = "hep-ph",
    reportNumber = "IFIC/23-30",
    doi = "10.1103/PhysRevD.109.035012",
    journal = "Phys. Rev. D",
    volume = "109",
    number = "3",
    pages = "035012",
    year = "2024"
}

@article{Coutinho:2024zyp,
    author = "Coutinho, Antonio M. and Karan, Anirban and Miralles, V{\'\i}ctor and Pich, Antonio",
    title = "{Light scalars within the $ \mathcal{CP} $-conserving Aligned-two-Higgs-doublet model}",
    eprint = "2412.14906",
    archivePrefix = "arXiv",
    primaryClass = "hep-ph",
    doi = "10.1007/JHEP02(2025)057",
    journal = "JHEP",
    volume = "02",
    pages = "057",
    year = "2025"
}

@article{Davila:2025goc,
    author = "D{\'a}vila, Juan Manuel and Karan, Anirban and Passemar, Emilie and Pich, Antonio and Vale Silva, Luiz",
    title = "{The Electric Dipole Moment of the electron in the decoupling limit of the aligned two-Higgs doublet model}",
    eprint = "2504.16700",
    archivePrefix = "arXiv",
    primaryClass = "hep-ph",
    doi = "10.1007/JHEP10(2025)053",
    journal = "JHEP",
    volume = "10",
    pages = "053",
    year = "2025"
}

@article{Li_2014,
   title={${B}_{s,d}^0 \to \ell^+ \ell^- $  decays in the aligned two-Higgs-doublet model},
   volume={2014},
   ISSN={1029-8479},
   url={http://dx.doi.org/10.1007/JHEP06(2014)022},
   DOI={10.1007/jhep06(2014)022},
   number={6},
   journal={Journal of High Energy Physics},
   publisher={Springer Science and Business Media LLC},
   author={Li, Xin-Qiang and Lu, Jie and Pich, Antonio},
   year={2014},
   month=Jun }

@misc{abbas2015flavourchangingdecaysalignedtwohiggsdoublet,
      title={Flavour-changing top decays in the aligned two-Higgs-doublet model}, 
      author={Gauhar Abbas and Alejandro Celis and Xin-Qiang Li and Jie Lu and Antonio Pich},
      year={2015},
      eprint={1503.06423},
      archivePrefix={arXiv},
      primaryClass={hep-ph},
      url={https://arxiv.org/abs/1503.06423}, 
}

@article{Kanemura:2021dez,
    author = "Kanemura, Shinya and Takeuchi, Michihisa and Yagyu, Kei",
    title = "{Probing double-aligned two-Higgs-doublet models at the LHC}",
    eprint = "2112.13679",
    archivePrefix = "arXiv",
    primaryClass = "hep-ph",
    reportNumber = "OU-HET-1116",
    doi = "10.1103/PhysRevD.105.115001",
    journal = "Phys. Rev. D",
    volume = "105",
    number = "11",
    pages = "115001",
    year = "2022"
}

@article{Cai:2024xjq,
    author = "Cai, Fang-Min and Fan, Rui-Lin and Li, Xin-Qiang and Yang, Ya-Dong",
    title = "{CP asymmetries of $t \rightarrow c \gamma $ and $t \rightarrow cg$ decays in the aligned two-Higgs-doublet model}",
    eprint = "2409.04179",
    archivePrefix = "arXiv",
    primaryClass = "hep-ph",
    doi = "10.1140/epjc/s10052-025-13965-w",
    journal = "Eur. Phys. J. C",
    volume = "85",
    number = "3",
    pages = "285",
    year = "2025"
}

@article{Kanemura:2022cth,
    author = "Kanemura, Shinya and Mondal, Tanmoy and Yagyu, Kei",
    title = "{Exploring wrong sign scenarios in the Yukawa-Aligned 2HDM}",
    eprint = "2211.08803",
    archivePrefix = "arXiv",
    primaryClass = "hep-ph",
    doi = "10.1007/JHEP02(2023)237",
    journal = "JHEP",
    volume = "02",
    pages = "237",
    year = "2023"
}

@article{Connell:2023jqq,
    author = "Connell, Joseph M. and Ferreira, Pedro and Haber, Howard E.",
    title = "{Accommodating hints of new heavy scalars in the framework of the flavor-aligned two-Higgs-doublet model}",
    eprint = "2302.13697",
    archivePrefix = "arXiv",
    primaryClass = "hep-ph",
    reportNumber = "SCIPP-22/02",
    doi = "10.1103/PhysRevD.108.055031",
    journal = "Phys. Rev. D",
    volume = "108",
    number = "5",
    pages = "055031",
    year = "2023"
}

@article{Enomoto:2022rrl,
    author = "Enomoto, Kazuki and Kanemura, Shinya and Mura, Yushi",
    title = "{New benchmark scenarios of electroweak baryogenesis in aligned two Higgs double models}",
    eprint = "2207.00060",
    archivePrefix = "arXiv",
    primaryClass = "hep-ph",
    reportNumber = "OU-HET-1147",
    doi = "10.1007/JHEP09(2022)121",
    journal = "JHEP",
    volume = "09",
    pages = "121",
    year = "2022"
}

@article{Cai:2022xha,
    author = "Cai, Fang-Min and Funatsu, Shuichiro and Li, Xin-Qiang and Yang, Ya-Dong",
    title = "{Rare top-quark decays $t \rightarrow cg(g)$ in the aligned two-Higgs-doublet model}",
    eprint = "2202.08091",
    archivePrefix = "arXiv",
    primaryClass = "hep-ph",
    doi = "10.1140/epjc/s10052-022-10815-x",
    journal = "Eur. Phys. J. C",
    volume = "82",
    number = "10",
    pages = "881",
    year = "2022"
}

@article{Hu:2016gpe,
    author = "Hu, Quan-Yi and Li, Xin-Qiang and Yang, Ya-Dong",
    title = "{$B^0\to K^{\ast 0}\mu^+\mu^-$ decay in the Aligned Two-Higgs-Doublet Model}",
    eprint = "1612.08867",
    archivePrefix = "arXiv",
    primaryClass = "hep-ph",
    doi = "10.1140/epjc/s10052-017-4748-2",
    journal = "Eur. Phys. J. C",
    volume = "77",
    number = "3",
    pages = "190",
    year = "2017"
}

@article{Conaci:2026djb,
    author = "Conaci, Angela and De Curtis, Stefania and Delle Rose, Luigi and Dey, Atri and Karan, Anirban and Moretti, Stefano and Razzaq, Maimoona",
    title = "{Electro-weak phase transitions and collider signals in the aligned 2-Higgs doublet model}",
    eprint = "2604.14099",
    archivePrefix = "arXiv",
    primaryClass = "hep-ph",
    doi = "10.1007/JHEP09(2026)023",
    journal = "JHEP",
    volume = "09",
    pages = "023",
    year = "2026"
}

@article{PhysRevD.35.3484,
  title = {Mass-matrix ansatz and flavor nonconservation in models with multiple Higgs doublets},
  author = {Cheng, T. P. and Sher, Marc},
  journal = {Phys. Rev. D},
  volume = {35},
  issue = {11},
  pages = {3484--3491},
  numpages = {0},
  year = {1987},
  month = Jun,
  publisher = {American Physical Society},
  doi = {10.1103/PhysRevD.35.3484},
  url = {https://link.aps.org/doi/10.1103/PhysRevD.35.3484}
}

@article{CVETI__1999,
   title={ONE-LOOP RENORMALIZATION GROUP EQUATIONS OF THE GENERAL FRAMEWORK WITH TWO HIGGS DOUBLET},
   volume={14},
   ISSN={1793-656X},
   url={http://dx.doi.org/10.1142/S0217751X99000385},
   DOI={10.1142/s0217751x99000385},
   number={05},
   journal={International Journal of Modern Physics A},
   publisher={World Scientific Pub Co Pte Lt},
   author={CVETIČ, G. and HWANG, S. S. and KIM, C. S.},
   year={1999},
   month=Feb, pages={769–798} }

@article{Cveti__1998,
   title={Higgs-mediated flavor-changing neutral currents in the general framework with two Higgs doublets: An RGE analysis},
   volume={58},
   ISSN={1089-4918},
   url={http://dx.doi.org/10.1103/PhysRevD.58.116003},
   DOI={10.1103/physrevd.58.116003},
   number={11},
   journal={Physical Review D},
   publisher={American Physical Society (APS)},
   author={Cvetič, G. and Hwang, S. S. and Kim, C. S.},
   year={1998},
   month=Oct }

@article{Jarlskog:1985ht,
    author = "Jarlskog, C.",
    title = "{Commutator of the Quark Mass Matrices in the Standard Electroweak Model and a Measure of Maximal CP Nonconservation}",
    reportNumber = "USIP-85-14",
    doi = "10.1103/PhysRevLett.55.1039",
    journal = "Phys. Rev. Lett.",
    volume = "55",
    pages = "1039",
    year = "1985"
}

@article{Wu:1985ea,
    author = "Wu, Dan-di",
    title = "{The Rephasing Invariants and CP}",
    reportNumber = "EFI-85-35-CHICAGO",
    doi = "10.1103/PhysRevD.33.860",
    journal = "Phys. Rev. D",
    volume = "33",
    pages = "860",
    year = "1986"
}

@article{Romao:2024gjx,
    author = "Rom{\~a}o, Jorge Crispim and Crispim Rom{\~a}o, Miguel",
    title = "{Combining evolutionary strategies and novelty detection to go beyond the alignment limit of the Z3 3HDM}",
    eprint = "2402.07661",
    archivePrefix = "arXiv",
    primaryClass = "hep-ph",
    reportNumber = "IPPP/24/04, CFTP/24-002",
    doi = "10.1103/PhysRevD.109.095040",
    journal = "Phys. Rev. D",
    volume = "109",
    number = "9",
    pages = "095040",
    year = "2024"
}

@misc{nomura2024cmaessimplepractical,
      title={cmaes : A Simple yet Practical Python Library for CMA-ES}, 
      author={Masahiro Nomura and Masashi Shibata},
      year={2024},
      eprint={2402.01373},
      archivePrefix={arXiv},
      primaryClass={cs.NE},
      url={https://arxiv.org/abs/2402.01373}, 
}

@article{Hansen2001,
  author={Hansen, Nikolaus and Ostermeier, Andreas},
  journal={Evolutionary Computation}, 
  title={Completely Derandomized Self-Adaptation in Evolution Strategies}, 
  year={2001},
  volume={9},
  number={2},
  pages={159-195},
  doi={10.1162/106365601750190398}}

@misc{hansen2023cmaevolutionstrategytutorial,
      title={The CMA Evolution Strategy: A Tutorial}, 
      author={Nikolaus Hansen},
      year={2023},
      eprint={1604.00772},
      archivePrefix={arXiv},
      primaryClass={cs.LG},
      url={https://arxiv.org/abs/1604.00772}, 
}

@article{Paschos:1976ay,
    author = "Paschos, E. A.",
    title = "{Diagonal Neutral Currents}",
    reportNumber = "BNL-21870",
    doi = "10.1103/PhysRevD.15.1966",
    journal = "Phys. Rev. D",
    volume = "15",
    pages = "1966",
    year = "1977"
}

@article{PhysRevD.15.1958,
  title = {Natural conservation laws for neutral currents},
  author = {Glashow, Sheldon L. and Weinberg, Steven},
  journal = {Phys. Rev. D},
  volume = {15},
  issue = {7},
  pages = {1958--1965},
  numpages = {0},
  year = {1977},
  month = Apr,
  publisher = {American Physical Society},
  doi = {10.1103/PhysRevD.15.1958},
  url = {https://link.aps.org/doi/10.1103/PhysRevD.15.1958}
}

@article{Yagyu_2016,
   title={Higgs boson couplings in multi-doublet models with natural flavour conservation},
   volume={763},
   ISSN={0370-2693},
   url={http://dx.doi.org/10.1016/j.physletb.2016.10.028},
   DOI={10.1016/j.physletb.2016.10.028},
   journal={Physics Letters B},
   publisher={Elsevier BV},
   author={Yagyu, Kei},
   year={2016},
   month=Dec, pages={102–107} }

@article{Pich_2009,
   title={Yukawa alignment in the two-Higgs-doublet model},
   volume={80},
   ISSN={1550-2368},
   url={http://dx.doi.org/10.1103/PhysRevD.80.091702},
   DOI={10.1103/physrevd.80.091702},
   number={9},
   journal={Physical Review D},
   publisher={American Physical Society (APS)},
   author={Pich, Antonio and Tuzón, Paula},
   year={2009},
   month=Nov }

@article{Jung_2011,
  title = {$\overline{B}\ensuremath{\rightarrow}{X}_{s}\ensuremath{\gamma}$ rate and $CP$ asymmetry within the aligned two-Higgs-doublet model},
  author = {Jung, Martin and Pich, Antonio and Tuz{\'o}n, Paula},
  journal = {Phys. Rev. D},
  volume = {83},
  issue = {7},
  pages = {074011},
  numpages = {8},
  year = {2011},
  month = Apr,
  publisher = {American Physical Society},
  doi = {10.1103/PhysRevD.83.074011},
  url = {https://link.aps.org/doi/10.1103/PhysRevD.83.074011}
}

@article{Jung_2012,
   title={Exclusive radiative B-meson decays within the aligned two-Higgs-doublet model},
   volume={2012},
   ISSN={1029-8479},
   url={http://dx.doi.org/10.1007/JHEP10(2012)063},
   DOI={10.1007/jhep10(2012)063},
   number={10},
   journal={Journal of High Energy Physics},
   publisher={Springer Science and Business Media LLC},
   author={Jung, Martin and Li, Xin-Qiang and Pich, Antonio},
   year={2012},
   month=Oct }

@article{Celis_2013,
   title={LHC constraints on two-Higgs doublet models},
   volume={2013},
   ISSN={1029-8479},
   url={http://dx.doi.org/10.1007/JHEP07(2013)053},
   DOI={10.1007/jhep07(2013)053},
   number={7},
   journal={Journal of High Energy Physics},
   publisher={Springer Science and Business Media LLC},
   author={Celis, Alejandro and Ilisie, Victor and Pich, Antonio},
   year={2013},
   month=Jul }

@article{Celis_2013_dez,
   title={Towards a general analysis of LHC data within two-Higgs-doublet models},
   volume={2013},
   ISSN={1029-8479},
   url={http://dx.doi.org/10.1007/JHEP12(2013)095},
   DOI={10.1007/jhep12(2013)095},
   number={12},
   journal={Journal of High Energy Physics},
   publisher={Springer Science and Business Media LLC},
   author={Celis, Alejandro and Ilisie, Victor and Pich, Antonio},
   year={2013},
   month=Dec }

@article{Ilisie_2014,
   title={Low-mass fermiophobic charged Higgs phenomenology in two-Higgs-doublet models},
   volume={2014},
   ISSN={1029-8479},
   url={http://dx.doi.org/10.1007/JHEP09(2014)089},
   DOI={10.1007/jhep09(2014)089},
   number={9},
   journal={Journal of High Energy Physics},
   publisher={Springer Science and Business Media LLC},
   author={Ilisie, Victor and Pich, Antonio},
   year={2014},
   month=Sep }

@article{Jung_2014,
   title={Electric dipole moments in two-Higgs-doublet models},
   volume={2014},
   ISSN={1029-8479},
   url={http://dx.doi.org/10.1007/JHEP04(2014)076},
   DOI={10.1007/jhep04(2014)076},
   number={4},
   journal={Journal of High Energy Physics},
   publisher={Springer Science and Business Media LLC},
   author={Jung, Martin and Pich, Antonio},
   year={2014},
   month=Apr }

@article{Ilisie_2015,
   title={New Barr-Zee contributions to $(g - 2)\mu$ in two-Higgs-doublet models},
   volume={2015},
   ISSN={1029-8479},
   url={http://dx.doi.org/10.1007/JHEP04(2015)077},
   DOI={10.1007/jhep04(2015)077},
   number={4},
   journal={Journal of High Energy Physics},
   publisher={Springer Science and Business Media LLC},
   author={Ilisie, Victor},
   year={2015},
   month=Apr }

@article{Cherchiglia:2016eui,
    author = {Cherchiglia, Adriano and Kneschke, Patrick and St{\"o}ckinger, Dominik and St{\"o}ckinger-Kim, Hyejung},
    title = "{The muon magnetic moment in the 2HDM: complete two-loop result}",
    eprint = "1607.06292",
    archivePrefix = "arXiv",
    primaryClass = "hep-ph",
    doi = "10.1007/JHEP10(2021)242",
    journal = "JHEP",
    volume = "01",
    pages = "007",
    year = "2017",
    note = "[Erratum: JHEP 10, 242 (2021)]"
}

@article{Chang:2015rva,
    author = "Chang, Qin and Li, Pei-Fu and Li, Xin-Qiang",
    title = "{${B_s^0}$ {\textendash} ${\bar{B}}_s^0$ mixing within minimal flavor-violating two-Higgs-doublet models}",
    eprint = "1505.03650",
    archivePrefix = "arXiv",
    primaryClass = "hep-ph",
    doi = "10.1140/epjc/s10052-015-3813-y",
    journal = "Eur. Phys. J. C",
    volume = "75",
    number = "12",
    pages = "594",
    year = "2015"
}

@article{Hu:2017qxj,
    author = "Hu, Quan-Yi and Li, Xin-Qiang and Yang, Ya-Dong",
    title = "{The $\boldsymbol{\Lambda _b\rightarrow \Lambda (\rightarrow p\pi ^-)\mu ^+\mu ^-}$ decay in the aligned two-Higgs-doublet model}",
    eprint = "1701.04029",
    archivePrefix = "arXiv",
    primaryClass = "hep-ph",
    doi = "10.1140/epjc/s10052-017-4794-9",
    journal = "Eur. Phys. J. C",
    volume = "77",
    number = "4",
    pages = "228",
    year = "2017"
}

@article{Altmannshofer:2012ar,
    author = "Altmannshofer, Wolfgang and Gori, Stefania and Kribs, Graham D.",
    title = "{A Minimal Flavor Violating 2HDM at the LHC}",
    eprint = "1210.2465",
    archivePrefix = "arXiv",
    primaryClass = "hep-ph",
    reportNumber = "FERMILAB-PUB-12-550-T, EFI-12-25, ANL-HEP-PR-12-75",
    doi = "10.1103/PhysRevD.86.115009",
    journal = "Phys. Rev. D",
    volume = "86",
    pages = "115009",
    year = "2012"
}

@article{Bai:2012ex,
    author = "Bai, Yang and Barger, Vernon and Everett, Lisa L. and Shaughnessy, Gabe",
    title = "{General two Higgs doublet model (2HDM-G) and Large Hadron Collider data}",
    eprint = "1210.4922",
    archivePrefix = "arXiv",
    primaryClass = "hep-ph",
    doi = "10.1103/PhysRevD.87.115013",
    journal = "Phys. Rev. D",
    volume = "87",
    pages = "115013",
    year = "2013"
}

@article{Duarte:2013zfa,
    author = "Duarte, Lucia and Gonz{\'a}lez-Sprinberg, Gabriel A. and Vidal, Jordi",
    title = "{Top quark anomalous tensor couplings in the two-Higgs-doublet models}",
    eprint = "1308.3652",
    archivePrefix = "arXiv",
    primaryClass = "hep-ph",
    reportNumber = "FTUV-13-1608",
    doi = "10.1007/JHEP11(2013)114",
    journal = "JHEP",
    volume = "11",
    pages = "114",
    year = "2013"
}

@article{Ayala:2016djv,
    author = "Ayala, Cesar and Gonz{\'a}lez-Sprinberg, Gabriel A. and Martinez, R. and Vidal, Jordi",
    title = "{The top right coupling in the aligned two-Higgs-doublet model}",
    eprint = "1611.07756",
    archivePrefix = "arXiv",
    primaryClass = "hep-ph",
    reportNumber = "FTUV-16-1123.8038, IFIC-16-76",
    doi = "10.1007/JHEP03(2017)128",
    journal = "JHEP",
    volume = "03",
    pages = "128",
    year = "2017"
}

@article{Han:2015yys,
    author = "Han, Tao and Kang, Sin Kyu and Sayre, Joshua",
    title = "{Muon $g-2$ in the aligned two Higgs doublet model}",
    eprint = "1511.05162",
    archivePrefix = "arXiv",
    primaryClass = "hep-ph",
    reportNumber = "PITT-PACC-1514, P15059",
    doi = "10.1007/JHEP02(2016)097",
    journal = "JHEP",
    volume = "02",
    pages = "097",
    year = "2016"
}

@article{Mileo:2014pda,
    author = "Mileo, Nicolas and Kiers, Ken and Szynkman, Alejandro",
    title = "{Probing sensitivity to charged scalars through partial differential widths: $\tau\rightarrow K\pi\pi\nu_{\tau}$ decays}",
    eprint = "1410.1909",
    archivePrefix = "arXiv",
    primaryClass = "hep-ph",
    doi = "10.1103/PhysRevD.91.073006",
    journal = "Phys. Rev. D",
    volume = "91",
    number = "7",
    pages = "073006",
    year = "2015"
}

@article{Akeroyd:2012yg,
    author = "Akeroyd, A. G. and Moretti, S. and Hernandez-Sanchez, J.",
    title = "{Light charged Higgs bosons decaying to charm and bottom quarks in models with two or more Higgs doublets}",
    eprint = "1203.5769",
    archivePrefix = "arXiv",
    primaryClass = "hep-ph",
    reportNumber = "SHEP-12-01, DCP-12-01",
    doi = "10.1103/PhysRevD.85.115002",
    journal = "Phys. Rev. D",
    volume = "85",
    pages = "115002",
    year = "2012"
}

@article{Cree:2011uy,
    author = "Cree, Graham and Logan, Heather E.",
    title = "{Yukawa alignment from natural flavor conservation}",
    eprint = "1106.4039",
    archivePrefix = "arXiv",
    primaryClass = "hep-ph",
    doi = "10.1103/PhysRevD.84.055021",
    journal = "Phys. Rev. D",
    volume = "84",
    pages = "055021",
    year = "2011"
}

@article{Serodio:2011hg,
    author = "Serodio, H.",
    title = "{Yukawa Alignment in a Multi Higgs Doublet Model: An effective approach}",
    eprint = "1104.2545",
    archivePrefix = "arXiv",
    primaryClass = "hep-ph",
    doi = "10.1016/j.physletb.2011.04.069",
    journal = "Phys. Lett. B",
    volume = "700",
    pages = "133--138",
    year = "2011"
}

@article{Lopez-Val:2013yba,
    author = "L{\'o}pez-Val, David and Plehn, Tilman and Rauch, Michael",
    title = "{Measuring extended Higgs sectors as a consistent free couplings model}",
    eprint = "1308.1979",
    archivePrefix = "arXiv",
    primaryClass = "hep-ph",
    doi = "10.1007/JHEP10(2013)134",
    journal = "JHEP",
    volume = "10",
    pages = "134",
    year = "2013"
}

@article{Ferreira_2010,
   title={Renormalization-group constraints on Yukawa alignment in multi-Higgs-doublet models},
   volume={688},
   ISSN={0370-2693},
   url={http://dx.doi.org/10.1016/j.physletb.2010.04.033},
   DOI={10.1016/j.physletb.2010.04.033},
   number={4-5},
   journal={Physics Letters B},
   publisher={Elsevier BV},
   author={Ferreira, P.M. and Lavoura, L. and Silva, João P.},
   year={2010},
   month=May, pages={341–344} }

@article{Botella_1995,
   title={Jarlskog-like invariants for theories with scalars and fermions},
   volume={51},
   ISSN={0556-2821},
   url={http://dx.doi.org/10.1103/PhysRevD.51.3870},
   DOI={10.1103/physrevd.51.3870},
   number={7},
   journal={Physical Review D},
   publisher={American Physical Society (APS)},
   author={Botella, F. J. and Silva, João P.},
   year={1995},
   month=Apr, pages={3870–3875} }

@article{bib:CKM-Cabibbo,
  title = {Unitary Symmetry and Leptonic Decays},
  author = {Cabibbo, Nicola},
  journal = {Phys. Rev. Lett.},
  volume = {10},
  issue = {12},
  pages = {531--533},
  numpages = {0},
  year = {1963},
  month = Jun,
  publisher = {American Physical Society},
  doi = {10.1103/PhysRevLett.10.531},
  url = {https://link.aps.org/doi/10.1103/PhysRevLett.10.531}
}

@article{Kobayashi:1973fv,
    author = "Kobayashi, Makoto and Maskawa, Toshihide",
    title = "{CP Violation in the Renormalizable Theory of Weak Interaction}",
    reportNumber = "KUNS-242",
    doi = "10.1143/PTP.49.652",
    journal = "Prog. Theor. Phys.",
    volume = "49",
    pages = "652--657",
    year = "1973"
}

@article{Grimus_2005,
   title={Renormalization of the neutrino mass operators in the multi-Higgs-doublet standard model},
   volume={39},
   ISSN={1434-6052},
   url={http://dx.doi.org/10.1140/epjc/s2004-02075-0},
   DOI={10.1140/epjc/s2004-02075-0},
   number={2},
   journal={The European Physical Journal C},
   publisher={Springer Science and Business Media LLC},
   author={Grimus, W. and Lavoura, L.},
   year={2005},
   month=Feb, pages={219–227} }

@article{deSouza:2022uhk,
    author = "de Souza, Fernando Abreu and Crispim Rom\~ao, Miguel and Castro, Nuno Filipe and Nikjoo, Mehraveh and Porod, Werner",
    title = "{Exploring parameter spaces with artificial intelligence and machine learning black-box optimization algorithms}",
    eprint = "2206.09223",
    archivePrefix = "arXiv",
    primaryClass = "hep-ph",
    doi = "10.1103/PhysRevD.107.035004",
    journal = "Phys. Rev. D",
    volume = "107",
    number = "3",
    pages = "035004",
    year = "2023"
}

@article{Boto:2025mmn,
    author = "Boto, Rafael and Rebelo, Tiago P. and Rom{\~a}o, Jorge C. and Silva, Jo{\~a}o P.",
    title = "{Machine Learning in the 2HDM2S model for Dark Matter}",
    eprint = "2509.01677",
    archivePrefix = "arXiv",
    primaryClass = "hep-ph",
    doi = "10.1007/JHEP04(2026)195",
    journal = "JHEP",
    volume = "04",
    pages = "195",
    year = "2026"
}

@article{deSouza:2025bpl,
    author = "de Souza, Fernando Abreu and Boto, Rafael and Crispim Rom{\~a}o, Miguel and Figueiredo, Pedro N. and Rom{\~a}o, Jorge C. and Silva, Jo{\~a}o P.",
    title = "{Unearthing large pseudoscalar Yukawa couplings with machine learning}",
    eprint = "2505.10625",
    archivePrefix = "arXiv",
    primaryClass = "hep-ph",
    reportNumber = "IPPP/25/28",
    doi = "10.1007/JHEP07(2025)268",
    journal = "JHEP",
    volume = "07",
    pages = "268",
    year = "2025"
}

@article{Boto:2025ovp,
    author = "Boto, Rafael and Matos, Jo{\~a}o A. C. and Rom{\~a}o, Jorge C. and Silva, Jo{\~a}o P.",
    title = "{Surveying the complex three Higgs doublet model with Machine Learning}",
    eprint = "2510.02445",
    archivePrefix = "arXiv",
    primaryClass = "hep-ph",
    doi = "10.1007/JHEP03(2026)182",
    journal = "JHEP",
    volume = "03",
    pages = "182",
    year = "2026"
}

@misc{pranjali2026nonresonantflavouredleptogenesisaligned,
      title={Non-resonant Flavoured leptogenesis with aligned two-Higgs doublet model and right-handed neutrinos}, 
      author={Km Pranjali and Indrani Chakraborty},
      year={2026},
      eprint={2610.13231},
      archivePrefix={arXiv},
      primaryClass={hep-ph},
      url={https://arxiv.org/abs/2610.13231}, 
}

\end{document}